\documentclass[preprint,12pt]{elsarticle}
\usepackage{amsmath,amssymb}
\usepackage[a4paper,left=22mm,right=22mm,top=24mm,bottom=24mm,headheight=14pt]{geometry}
\usepackage{iftex}
\ifPDFTeX
  \usepackage[T1]{fontenc}
  \usepackage[utf8]{inputenc}
  \usepackage{lmodern}
\fi
\biboptions{numbers,sort&compress}
\makeatletter
\def\ps@pprintTitle{\let\@oddhead\@empty\let\@evenhead\@empty\def\@oddfoot{\hfil\thepage\hfil}\let\@evenfoot\@oddfoot}
\makeatother
\usepackage{graphicx,booktabs,placeins}
\usepackage[unicode,hidelinks]{hyperref}
\newcommand{\mystatement}[1]{\par\noindent\textbf{#1}\quad}
\begin{document}
\hypersetup{pdfauthor={Chong-Bo Zhou}}
\begin{frontmatter}
\title{Geometric weighting of variational reconstruction for wall shear on stretched quadrilateral meshes}
\author{Chong-Bo Zhou\corref{cor1}}
\ead{zcb20@tsinghua.org.cn}
\cortext[cor1]{Corresponding author.}
\address{Independent researcher, Pudong New Area, Shanghai 200120, China}
\begin{abstract}
Geometric weights set the relative influence of long and short faces on the velocity gradient reconstructed in a stretched cell. We derive a reference weight from the minimum gradient energy required to sustain a unit difference between two cell averages. On adjacent rectangles the resulting multiplier of the face integral is proportional to the inverse centroid distance. On general quadrilaterals an equilibrated flux provides an estimate of the energy. We construct a family of positive corrections that preserve the kernel of the reconstruction and select the geometric functions by their effect on wall shear. The selection accounts for both the reconstruction error at exact averages and the change in this error when the averages are computed. On a prescribed table of wedge-flow sensitivities, at least nine of seventeen candidate functions are needed to retain 90\% of the best common first-order decrease. The best nine retain 92.34\%. We then fit their coefficients at finite amplitude. At fixed derivative weights, replacing the square-root weight by the resulting rule reduces the relative shear error by 7.60\% in a converging wedge and 31.30\% on the inner wall of a polygonal annulus. Skin-friction discrepancies decrease by 5.96\% and 5.85\% against two turbulent flat-plate references and by 1.45\% in reconstruction from a prescribed airfoil velocity field.
\end{abstract}

\end{frontmatter}

\FloatBarrier
\section{Introduction}\label{intro}
In a wall-resolved computation of viscous flow, the grid spacing normal to the wall is often much smaller than the tangential spacing. The resulting quadrilateral cells have two long faces and two short ones. The wall shear stress depends on the normal derivative of tangential velocity, which is sensitive to the way in which a reconstruction combines information across these faces. Studies of unstructured finite volumes have documented this sensitivity for both gradient reconstruction and viscous flux integration on anisotropic grids~\cite{mavr,visflux,aspect}.

High-order finite volume methods reconstruct a polynomial from cell averages and boundary data to evaluate derivatives and fluxes~\cite{fvvis}. On a stretched mesh, the choice of neighboring cells and the weighting of their contributions affect the accuracy of the recovered derivatives. Jalali and Ollivier-Gooch studied polynomial reconstruction on highly anisotropic triangles and applied higher-order finite volumes to turbulent compressible flow~\cite{fvanis,fvhigh}. Syrakos et al. examined the effects of geometry and weighting in a common projection framework for least-squares and Green–Gauss gradients~\cite{unify}. In a compact variational reconstruction, the corresponding choice concerns the penalty assigned to the face shared by two cells.

Wang et al. developed compact least-squares schemes in one and two dimensions and subsequently formulated variational reconstruction as a minimization of intercell jumps~\cite{wang1,wang2,wang}. The resulting quadratic functional admits two distinct choices of weights. Derivative weights set the relative penalties for different orders of differentiation. A geometric weight multiplies all orders on one face. Pan et al. used Taylor factors for the derivatives~\cite{pan}. Huang et al. combined spectral derivative weights with a geometric factor for mixed meshes with large aspect ratios~\cite{huang}. The algebraic structure of the variational problem has also led to efficient iterative solvers for the reconstruction coefficients~\cite{vrcg}.

Earlier work optimized derivative weights on triangular meshes and then selected derivative and geometric weights jointly on stretched meshes~\cite{zhou,stretch}. Joint optimization leaves the contribution of the geometric weight difficult to isolate. In particular, with equality constraints on the boundary, inverse-distance and square-root weighting give identical minimizers on uniform rectangular grids of any aspect ratio. Grading the grid can break this equivalence. We hold the derivative weights fixed to isolate the dependence of the face penalty on face length, centroid spacing and the variation of spacing across the mesh.

The minimum gradient energy for a prescribed difference between two cell averages provides a local scale for the face penalty (Sec. \ref{method}). We use this scale to construct a family of positive geometric weights (Sec. \ref{design}). A wall derivative depends on several faces, and the reconstruction also changes the cell averages through the numerical fluxes. Section \ref{calibration} accounts for both effects in selecting the geometric functions and fitting their coefficients. Section \ref{results} examines the resulting wall shear in laminar and turbulent flows.

\FloatBarrier
\section{Variational reconstruction and the scale of the geometric weight}\label{method}
\subsection{Wall shear and the reconstruction functional}
Consider a two-dimensional laminar flow of unit density and constant kinematic viscosity \(\nu\). Let \(u\) be the velocity in Cartesian coordinates \(x,y\). At the wall, \(n\) is the unit normal pointing out of the fluid and \(t_w\) is a unit tangent. With \(\nabla u\) the velocity gradient and the superscript \(\mathsf T\) denoting transpose, the tangential traction \(\tau\) exerted on the fluid is

\begin{equation}\label{traction}
\tau=\nu\,t_w\cdot(\nabla u+\nabla u^{\mathsf T})n .
\end{equation}
Write \(\partial_n\) for differentiation along \(n\). On a stationary straight wall with no slip, \(\tau=\nu\,t_w\cdot\partial_n u\). Evaluating this derivative from finite volume data requires the polynomial in the wall cell, which is constrained by the cell means and by neighboring polynomials on the shared faces.

Let \(V_K\) and \(x_K\) be the area and area centroid of a strictly convex quadrilateral cell \(K\) with straight sides. For the scalar reconstruction, \(u\) denotes one velocity component at a time. Its prescribed mean on \(K\) is \(m_K\) and its reconstruction is a polynomial \(u_K\) of total degree at most three. In the wall stress and flow equations \(u\) denotes the full velocity vector. Subtracting the cell average from each nonconstant basis function leaves nine free coefficients per cell. An interior face \(f\) separates cells \(L\) and \(R\). Let \(S_f\) be its length and \(n_f\) its unit normal from \(L\) to \(R\). For a scalar or vector field \(v\) with traces \(v_L,v_R\), define the jump \([v]_f=v_L-v_R\). The centroid distance is \(d_f=|x_R-x_L|\) and its normal component is \(d_{n,f}=|(x_R-x_L)\cdot n_f|\).

Let \(\beta\) collect the positive geometric weights \(\beta_f\) on all interior faces. For derivative order \(m=0,\ldots,3\), the positive weight \(W_m\) is common to all faces, with \(W_0=1\). The operators \(\partial_x,\partial_y\) denote the two Cartesian partial derivatives. The index \(j=0,\ldots,m\) counts differentiations with respect to \(y\), leaving \(m-j\) with respect to \(x\). Write \(\mathrm{d}s\) for arc length, \(\mathcal J_f\) for the mean squared jumps on face \(f\) summed over orders, and \(J_\beta\) for their weighted sum. For each component, the reconstruction minimizes~\cite{wang}

\begin{equation}\label{functional}
\begin{aligned}J_\beta(u)&=\sum_{f}\beta_f\,\mathcal J_f(u),\\\mathcal J_f(u)&=\frac{1}{S_f}\int_f\sum_{m=0}^{3} W_m d_f^{2m}\sum_{j=0}^{m}\left[\partial_x^{m-j}\partial_y^j u\right]_f^2\,\mathrm{d}s .\end{aligned}
\end{equation}
Each distinct Cartesian derivative of order \(m\) occurs once. Because \(\mathcal J_f\) is a face average, the multiplier of the physical line integral is \(\beta_f/S_f\). The laminar calculations impose cell means and prescribed velocity traces as equality constraints. Multiplying all \(\beta_f\) by one positive constant therefore leaves the minimizers unchanged.

We denote the inverse-distance and square-root rules by P and H, respectively. In the face-average convention, we take their respective multipliers \(P_f,H_f\) to be

\begin{equation}\label{referencescale}
P_f=\frac{S_f}{d_f},\qquad H_f=S_f\sqrt{\frac{S_f}{d_f}} .
\end{equation}
Thus P multiplies the physical line integral by \(P_f/S_f=1/d_f\), using the Euclidean distance between the two area centroids. H uses \(H_f/S_f=\sqrt{S_f/d_f}\)~\cite{huang}. We reserve the label S for the proposed geometric rule. The subscripted symbol \(S_f\) always denotes face length.

\subsection{Two adjacent rectangles}
\begin{figure}[!htbp]
\centering
\includegraphics[width=1.0\linewidth]{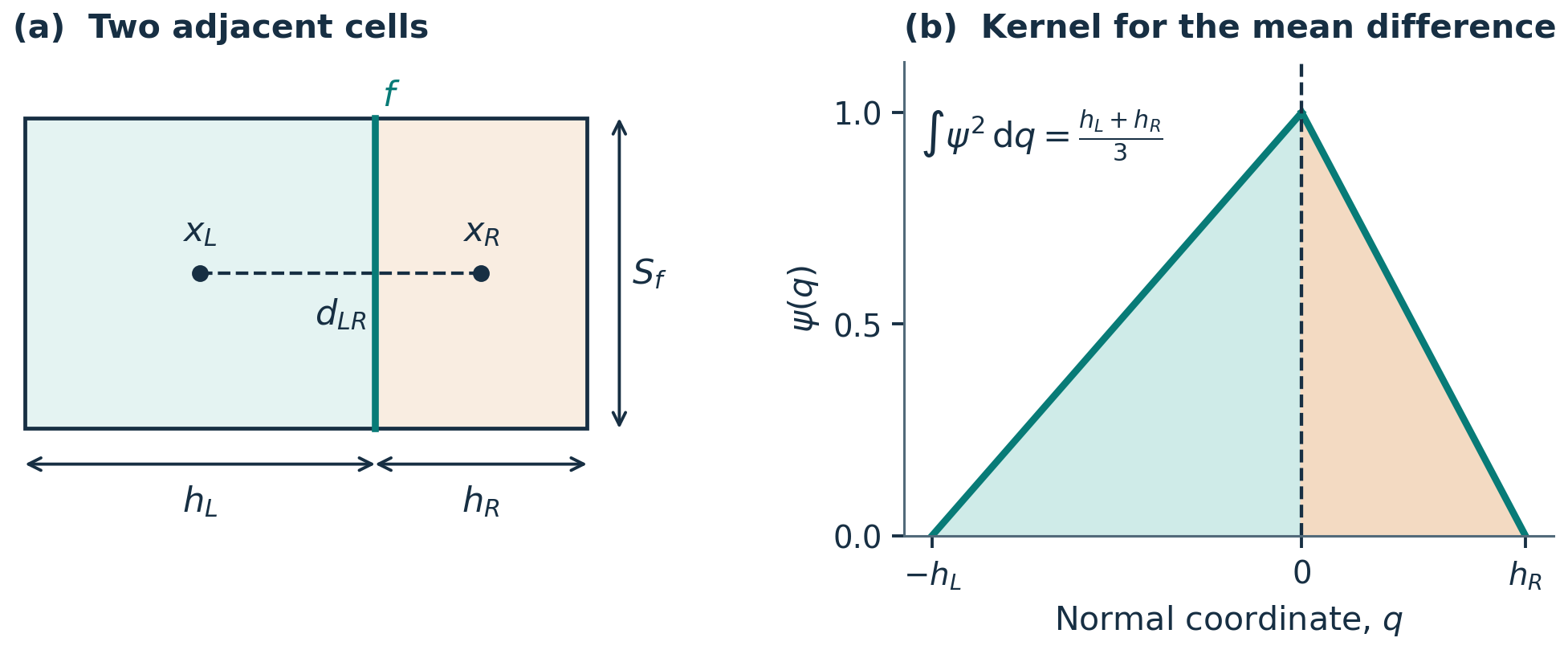}
\caption{Two-cell model. (a) The centroid separation \(d_{LR}=d_f\) is normal to the common face. (b) The piecewise linear kernel \(\psi\) represents the difference of the cell averages. The coordinate \(q\) increases from \(L\) to \(R\) and vanishes on the face.}\label{twocells}
\end{figure}

Consider the two rectangles in Fig. \ref{twocells}(a). Their widths normal to the common face are \(h_L\) and \(h_R\), so \(d_f=(h_L+h_R)/2\). Dividing the two weights in Eq. \eqref{referencescale} gives

\begin{equation}\label{areaweight}
\frac{H_f}{P_f}=\sqrt{S_f d_f}=\sqrt{\frac{V_L+V_R}{2}} .
\end{equation}
Thus \(H_f/P_f\) is constant across a uniform rectangular mesh, even when the cells are highly stretched. On a graded rectangular mesh the ratio decreases with the area of the adjacent cells. Relative to \(P_f\), \(H_f\) then assigns less weight to faces in the finer layers. To examine the underlying distance dependence, it is useful to isolate the part of Eq. \eqref{functional} that is already present for cellwise constants.

Set \(u_L=m_L\), \(u_R=m_R\), and denote the difference of the prescribed means by \(\delta=m_R-m_L\). Then \(\mathcal J_f=\delta^2\), independent of geometry. To measure the energy required by this contrast, consider a scalar field \(v\) with these averages and matching traces. Let \(\Omega_f\) be the interior of the union of the two closed cells, \(\mathrm{d}A\) the area element and \(\overline v_K\) the area average of \(v\) on \(K\). We use the Sobolev space \(H^1(\Omega_f)\) of square-integrable functions with square-integrable first weak derivatives. The minimum gradient energy \(G_f^\star\) for unit contrast is defined by

\begin{equation}\label{anchors}
G_f^\star=\inf_{\substack{v\in H^1(\Omega_f)\\\overline v_R-\overline v_L=1}}\int_{\Omega_f}|\nabla v|^2\,\mathrm{d}A .
\end{equation}
Adding a constant fixes the common offset of the two averages without changing the energy. Scaling a unit-contrast field by \(\delta\) then gives

\begin{equation}\label{contrastenergy}
\inf_{\substack{v\in H^1(\Omega_f)\\\overline v_L=m_L,\ \overline v_R=m_R}}\int_{\Omega_f}|\nabla v|^2\,\mathrm{d}A=G_f^\star\delta^2 .
\end{equation}
For \(\delta\ne0\) the inverse scaling gives the reverse inequality, and a constant attains zero when \(\delta=0\). The two quadratic costs, \(\beta_f\delta^2\) and \(G_f^\star\delta^2\), now have the same dependence on the data. We therefore use \(G_f^\star\) as the scale of the penalty. The matching-trace condition applies only to the comparison field. This local argument leaves the optimal relative penalties for the full cubic reconstruction undetermined.

For the rectangles in Fig. \ref{twocells}, tangential averaging at each normal position preserves both cell averages. By Cauchy–Schwarz, the energy of the average cannot exceed the normal part of the original energy. Let \(q\) be the normal coordinate measured from the common face toward \(R\), and denote the derivative of the average \(v(q)\) by \(v^\prime(q)\). A piecewise linear kernel \(\psi\), zero at the two outer ends and unity on the common face, represents the difference of means. For unit contrast, integration by parts gives

\begin{equation}\label{kernel}
1=\int_{-h_L}^{h_R} v^\prime(q)\psi(q)\,\mathrm{d}q,\qquad \psi(q)=\begin{cases}1+q/h_L,&-h_L\leq q\leq0,\\1-q/h_R,&0<q\leq h_R.\end{cases}
\end{equation}
Since \(\int_{-h_L}^{h_R}\psi^2\,\mathrm{d}q=(h_L+h_R)/3\), the integral of \((v^\prime)^2\) is at least \(3/(h_L+h_R)\). The derivative \(v^\prime=3\psi/(h_L+h_R)\) attains the bound. Multiplication by the face length yields

\begin{equation}\label{rectangle}
G_f^\star=\frac{3S_f}{h_L+h_R}=\frac{3}{2}P_f .
\end{equation}
The two-cell energy thus recovers the inverse-distance dependence of the line-integral multiplier. The common factor \(3/2\) has no effect on the constrained reconstruction. Extension to a general quadrilateral requires a measure of cell shape. Prediction of wall shear also requires the contributions of the other faces.

\subsection{Energy scale on a quadrilateral pair}
For nonparallel or skewed cells, tangential averaging need not preserve the two means. We instead express their difference as an integral against the gradient. We use the normal-flux continuity condition of equilibrated flux reconstruction~\cite{fluxrec,equi}. On \(\Omega_f\), choose a vector flux \(\boldsymbol q\) with continuous normal component across \(f\), zero normal flux on the exterior boundary, and divergence \(1/V_R\) in \(R\) and \(-1/V_L\) in \(L\). For unit contrast, integration by parts gives \(1=-\int_{\Omega_f}\boldsymbol q\cdot\nabla v\,\mathrm{d}A\). Thus Cauchy–Schwarz gives, for every admissible flux,

\begin{equation}\label{fluxbound}
G_f^\star\geq\left(\int_{\Omega_f}|\boldsymbol q|^2\,\mathrm{d}A\right)^{-1}.
\end{equation}
The bound is attained by the negative gradient of the Riesz representative of the difference of cell means, as shown in the supplementary material. This suggests minimizing the flux norm in a finite trial space. The first trial space uses a Piola mapping from the reference square~\cite{piola}. When the geometry permits, we also construct a flux on a strip. Minimizing the flux energy maximizes its reciprocal. With admissible fluxes and exact integrals, the larger of the two lower bounds is still a lower bound for \(G_f^\star\). We denote the computed maximum by \(G_f\) and use it as a numerical estimate, since geometric tolerances and quadrature enter the computation.

In two dimensions \(G_f\) is dimensionless, whereas \(H_f\) has units of length. Let \(\overline V\) be the arithmetic mean of the cell areas on the reconstruction mesh. We introduce a length scale \(\widetilde G_f\) based on \(G_f\) and denote the logarithm of its ratio to \(H_f\) by \(a_f\).

\begin{equation}\label{scale}
\widetilde G_f=\frac23\sqrt{\overline V}\,G_f,\qquad a_f=\log\frac{\widetilde G_f}{H_f} .
\end{equation}
The factor \(2/3\) removes the constant in Eq. \eqref{rectangle}. For a rectangular pair with \(G_f=G_f^\star\), one has \(\widetilde G_f=\sqrt{\overline V}\,P_f\). Thus \(a_f\) measures a change in local area relative to the mesh average. On a general quadrilateral pair it also depends on shape.

\FloatBarrier
\section{A family of geometric weights for stretched quadrilateral meshes}\label{design}
On a uniform rectangular grid, multiplying every face weight by the same area factor cannot change the reconstructed polynomial. A change in the relative penalties on long and short faces can. We first describe the geometry that distinguishes these faces. We then construct a reference weight \(B_f\) and allow a bounded correction to its logarithm. We leave the functions in this correction and their coefficients free until we examine wall shear in Sec. \ref{calibration}.

\subsection{Face orientation, grading and departure from parallelism}
The aspect ratio of a cell alone cannot distinguish its faces. To distinguish the long and short faces, we compare \(S_f\) with \(d_{n,f}\) and keep the sign of the difference. Let \(z_f\) measure this contrast and \(g_f\) the relative area change across the face,

\begin{equation}\label{sizes}
z_f=\frac{S_f^2-d_{n,f}^2}{S_f^2+d_{n,f}^2},\qquad g_f=\frac{|V_L-V_R|}{V_L+V_R} .
\end{equation}
On a uniform mesh of highly elongated rectangles, \(z_f\) approaches \(+1\) on the long faces and \(-1\) on the short ones. The quantity \(g_f\) vanishes in both directions. Number the edges of \(K\) cyclically by \(j=1,\ldots,4\). Let \(l_{K,j}\) be the corresponding directed edge vectors and \(\widehat l_{K,j}\) their unit vectors. Write \(l_{K,f}\) for the edge on \(f\) and \(l_{K,f}^{\mathrm{opp}}\) for the opposite edge. With \(\det\) denoting the planar determinant of two vectors, we measure the overall angular departure by \(p_f\geq0\) and the opening of the pair containing \(f\) by \(D_f\).

\begin{equation}\label{angles}
\begin{aligned}p_f^2&=\frac12\sum_{K\in\{L,R\}}\sum_{j=1}^2\det(\widehat l_{K,j},\widehat l_{K,j+2})^2,\\D_f&=\frac12\sum_{K\in\{L,R\}}\frac{|\det(l_{K,f},l_{K,f}^{\mathrm{opp}})|}{2V_K}.\end{aligned}
\end{equation}
The product \(g_fD_f\) vanishes when the neighbors have equal area or when both opposite edges associated with \(f\) are parallel to it. Let \(C\) be the sum of these products over all interior faces and \(\eta\) the resulting mesh-wide interpolation factor between the two reference weights. We set

\begin{equation}\label{gate}
C=\sum_f g_f D_f,\qquad \eta=\min\{1,C^2\} .
\end{equation}
All sums over faces in this section run over the interior faces of the reconstruction mesh. On a mesh of parallelograms, \(D_f=0\) throughout and \(\eta=0\). Once \(C\geq1\), \(\eta=1\). The quadratic transition gives little weight to small departures from \(C=0\). Its form and threshold are prescribed. \ref{grading} relates \(C\) to the spacings in the wedge and the annulus.

\subsection{Reference weight for graded and distorted cells}
First consider grids with parallel opposite edges and variable spacing. We denote the grading weight by \(R_f^{\,g}\). Under equality constraints only relative penalties affect the minimizer. For any array \(y\) of face values \(y_f\), write \(\operatorname{osc}y=\max_f y_f-\min_f y_f\). Let \(b>0\) bound the range of the logarithmic correction. Define \(\Pi_b\) to shift the minimum to zero and contract the range if needed, with \(f^\prime\) running over the interior faces.

\begin{equation}\label{project}
\Pi_b(y)_f=\begin{cases}0,&\operatorname{osc}y=0,\\(y_f-\min_{f^\prime}y_{f^\prime})\min\{1,b/\operatorname{osc}y\},&\operatorname{osc}y>0.\end{cases}
\end{equation}
When the range is at most \(b\), the subtraction leaves every pairwise difference unchanged. For a larger range, a uniform contraction limits the ratio of the largest to the smallest exponential factor to \(\exp b\) and preserves their order.

Let \(n_{xf},n_{yf}\) be the two Cartesian components of \(n_f\) and put \(T=\sum_f g_f^2\). To measure alignment of the grading, we form the sum of double-angle unit vectors with weights \(g_f^2\). Denote the normalized squared magnitude of this sum by \(\Omega\),

\begin{equation}\label{gradedir}
\Omega=\frac{\left[\sum_f g_f^2(n_{xf}^2-n_{yf}^2)\right]^2+\left[2\sum_f g_f^2 n_{xf}n_{yf}\right]^2}{1+T^2} .
\end{equation}
Reversing a face normal leaves \(\Omega\) unchanged. The triangle inequality gives \(0\leq\Omega\leq T^2/(1+T^2)\), with equality in the upper bound when all faces with \(g_f>0\) have parallel normals. The sum can be small when grading occurs in two orthogonal directions of comparable strength. We combine this measure with a local function \(L_f\) of face orientation, area variation and the opening of opposite edges. Let \(L\) collect the values \(L_f\) over all interior faces. Preliminary numerical tests led to the following grading weight.

\begin{equation}\label{grade}
L_f=z_f^2(1-z_f/3)+(1-z_f^2)(5a_f/8+3g_fz_f)+p_f(64g_f+5z_f) .
\end{equation}
\begin{equation}\label{parentgrade}
R_f^{\,g}=H_f\exp\!\left[\Pi_{\log 2}(L)_f+\tfrac12\Omega(1-z_f)\log 2\right] .
\end{equation}
The first term in \(L_f\) distinguishes long and short faces even on a uniform grid. In the second term the factor \(1-z_f^2\) attenuates the effects of \(a_f\) and \(g_fz_f\) at large stretch. The last term couples nonparallelism to area contrast and face orientation. The directional term in Eq. \eqref{parentgrade} gives a larger multiplier to smaller \(z_f\) when \(\Omega>0\). Both contributions to the exponent lie in \([0,\log 2]\), so \(1\leq R_f^{\,g}/H_f\leq4\).

Tests with curved boundaries fixed the constants 64 and 5. A separate comparison on 66 development cases selected the coefficients \(5/8\) and 3 from a discrete grid, after which the directional correction was retained on the same cases. The supplementary material describes this calibration. We keep \(R_f^{\,g}\) fixed throughout the subsequent optimization.

For cells with nonparallel opposite edges we use the two scales from Sec. \ref{method}. Both are positive and have units of length. Linear interpolation of their logarithms gives, for \(0\leq\chi\leq1\),

\begin{equation}\label{blend}
H_f^\chi\widetilde G_f^{\,1-\chi}=H_f\exp[(1-\chi)a_f] .
\end{equation}
For an adjacent rectangular pair with exact energy, this expression is \(\sqrt{\overline V}\,P_f[(V_L+V_R)/(2\overline V)]^{\chi/2}\). Thus \(\chi\) controls the power of the relative local area. Using \(\eta\) from Eq. \eqref{gate} to interpolate between \(R_f^{\,g}\) and Eq. \eqref{blend} gives the reference weight

\begin{equation}\label{parent}
B_f=(R_f^{\,g})^{1-\eta}\left(H_f^\chi\widetilde G_f^{\,1-\chi}\right)^\eta .
\end{equation}
\subsection{A bounded family of corrections}
Let \(J\) index any finite collection of dimensionless geometric functions \(F_j\) on the interior faces. To compare functions of different magnitudes, let \(l_j\) and \(u_j\) be the minimum and maximum of \(F_j\) on the mesh. Its normalized value \(\phi_{fj}\) on face \(f\) is

\begin{equation}\label{feature}
\phi_{fj}=\frac{F_j(f)-(u_j+l_j)/2}{\max\{(u_j-l_j)/2,2^{-14}\}} .
\end{equation}
This gives \(|\phi_{fj}|\leq1\), and a constant function contributes zero. The lower bound on the denominator limits amplification of roundoff for nearly constant functions. Let \(\theta\) collect the real coefficients \(\theta_j\), and let \(y_f\) be the logarithmic increment before the range limit. The corrected weights form the family

\begin{equation}\label{logform}
y_f=\sum_{j\in J}\theta_j\phi_{fj},\qquad \beta_f=B_f\exp\!\left[\eta\,\Pi_{\log 4}(y)_f\right] .
\end{equation}
Adding a constant to \(y\) leaves \(\Pi_{\log 4}(y)\) unchanged. The same factor \(\eta\) that enters the reference weight also controls the correction. Hence the whole family reduces to \(R_f^{\,g}\) at \(\eta=0\). Two properties follow before any functions are selected.

\subsection{Limit on a uniform rectangular grid}
Consider a uniform grid of rectangles on which both orientations occur among the interior faces. Let \(\lambda\geq1\) denote the ratio of the longer to the shorter side and set \(z_\ast=(\lambda^2-1)/(\lambda^2+1)\). Then \(z_f=z_\ast\) on a long face and \(z_f=-z_\ast\) on a short one. Using the exact rectangular energy, \(a_f=g_f=p_f=D_f=0\), so \(\Omega=\eta=0\) and \(\beta_f=R_f^{\,g}\). Equation \eqref{grade} reduces to \(L_f=z_f^2(1-z_f/3)\).

The short-face value of \(L_f\) exceeds the long-face value by \(2z_\ast^3/3\) for \(\lambda>1\). Since \(0\leq z_\ast<1\) and \(\log 2=\int_1^2 x^{-1}\,\mathrm dx>2/3\) by strict convexity, this difference is below the range limit. Equation \eqref{project} subtracts the minimum without contracting the range. We obtain

\begin{equation}\label{uniformlimit}
\left.\frac{\beta_f}{H_f}\right|_{\mathrm{long}}=1,\qquad \left.\frac{\beta_f}{H_f}\right|_{\mathrm{short}}=\exp\!\left(\frac{2z_\ast^3}{3}\right) .
\end{equation}
Both factors equal one on a square grid. As the aspect ratio increases, every member of the family strengthens the short-face penalty relative to H by a factor approaching \(\exp(2/3)\simeq1.948\). The distinction between the two face orientations comes entirely from \(R_f^{\,g}\). In comparison, the ratio of H to P in Eq. \eqref{areaweight} is the same for both orientations.

\subsection{Positivity and the constrained reconstruction}
The coefficients \(\theta_j\) can have either sign. Equation \eqref{logform} exponentiates a bounded increment, making each face weight strictly positive. Let \(B\) collect the reference weights \(B_f\) and \(J_B\) denote Eq. \eqref{functional} with \(\beta_f=B_f\). The effect of reweighting on the constrained minimum can be estimated by a Kantorovich-type inequality~\cite{kantor}.

\mystatement{Proposition 1}For fixed means and boundary constraints, let \(u_\beta\) and \(u_B\) minimize \(J_\beta\) and \(J_B\), respectively. Then \(1\leq\beta_f/B_f\leq4^\eta\). The quadratic forms have the same kernel, and

\begin{equation}\label{energy}
J_B(u_\beta)\leq\frac{(1+4^\eta)^2}{4\cdot4^\eta}J_B(u_B)\leq\frac{25}{16}J_B(u_B).
\end{equation}
\mystatement{Proof}Collect the jumps of \(u_\beta\) and \(u_B\) into arrays \(X\) and \(Y\). Use the inner product \(\langle\cdot,\cdot\rangle_B\) induced by the weights in \(J_B\), with \(\|X\|_B^2=J_B(u_\beta)\) and \(\|Y\|_B^2=J_B(u_B)\). Let \(\mathcal T\) multiply each face block by \(\beta_f/B_f\). With \(I\) the identity and \(M=4^\eta\), Eq. \eqref{project} gives \(I\leq\mathcal T\leq MI\) in the quadratic-form order. Positive scaling of each face block preserves the kernel. The admissible jump arrays form an affine space. Stationarity in the direction \(Y-X\) gives \(\langle\mathcal T X,X\rangle_B=\langle\mathcal T X,Y\rangle_B\). For \(X\ne0\) define the Rayleigh quotient \(a=\langle\mathcal T X,X\rangle_B/\|X\|_B^2\). Every scalar multiplier \(q\in[1,M]\) satisfies \(q^2\leq(1+M)q-M\). Applying this inequality to each block and using Cauchy–Schwarz gives

\begin{equation}\label{energyproof}
\|X\|_B^2\leq \frac{(1+M)a-M}{a^2}\|Y\|_B^2\leq\frac{(1+M)^2}{4M}\|Y\|_B^2 .
\end{equation}
The second inequality follows from \(((1+M)a-2M)^2\geq0\). Since \(1\leq M\leq4\), the factor is at most \(25/16\). For \(X=0\) the result holds directly.

In particular, if the quadratic form for \(B\) is positive definite on variations satisfying the homogeneous constraints, the same holds for every member of the family. This is the definiteness condition on the constraint null space in a saddle-point formulation~\cite{saddle}. On a connected mesh, a variation of zero energy has matching derivatives through order three on every common face. The Taylor polynomials at a point of that face then coincide, so all cells share a single polynomial of degree at most three. Positive definiteness requires that the zero-mean and homogeneous boundary constraints exclude every nonzero such polynomial. Equation \eqref{energy} concerns the jump functional on the same feasible set. The effect on wall shear when the means change must be determined separately.

\FloatBarrier
\section{Optimization of geometric weights for wall shear}\label{calibration}
Equation \eqref{energy} holds for every choice of \(J\). We select the functions by maximizing a common first-order decrease in wall-shear error over a prescribed set of flows. This choice treats wall shear as the output of interest, as in output-based error analysis~\cite{output}. We denote the derivative weights previously optimized for viscous vortex transport on triangular meshes by OW and hold them fixed throughout the selection and calibration~\cite{vrprior}.

\subsection{Geometric information and candidate functions}
The ratios of the geometric face weights should be independent of the units of length, the orientation of the coordinate axes and the labelling of the two cells. Under a similarity of scale \(s>0\), edge lengths and areas scale by \(s\) and \(s^2\). The two-dimensional gradient energy is unchanged because the squared gradient scales by \(s^{-2}\). With exact energy, \(H_f\) and \(\widetilde G_f\) thus both scale by \(s\). Their logarithmic ratio \(a_f\), the two contrasts \(z_f,g_f\), and the shape measures \(p_f,D_f\) are dimensionless and unchanged by interchanging \(L,R\) or reversing the normal.

To distinguish the two face orientations, let \(r_f=S_f/d_{n,f}>0\). For a positive scalar \(r\), write \(z(r)=(r^2-1)/(r^2+1)\). The contrast in Eq. \eqref{sizes} then satisfies

\begin{equation}\label{parity}
z_f=z(r_f)=\tanh(\log r_f),\qquad z(1/r_f)=-z(r_f) .
\end{equation}
When naming candidate functions, we suppress the face subscript \(f\). Thus \(z,g,D\) stand for \(z_f,g_f,D_f\). Interchanging the two lengths changes the sign of \(z\) while preserving \(z^2\). We therefore retain the lowest nonconstant odd and even powers, \(z\) and \(z^2\). For another scalar \(q\), a term \(q\) allows the same response on both orientations and \(qz\) allows a change of sign. For instance, \(g\) measures the area contrast across a face, whereas \(gz\) distinguishes the effects of this contrast on long and short faces. We keep \(D\) alone because it already refers to the particular pair of opposite edges containing the face.

Two further observations concern the size of the cells and their proximity to a boundary. Equal neighboring areas give \(g_f=0\) even in a finely resolved wall layer. We locate the pair relative to the mean area by \(v_f\). For a cell \(K\), let \(b_K=1\) if at least one edge has no neighbor on the reconstruction mesh and \(b_K=0\) otherwise. Open boundaries and the cut edges of a reconstructed strip count in this definition. Let \(w_f\) be the fraction of the two cells that meet a boundary. The indicators \(w_{1f},w_{2f}\) distinguish one such cell from two, with \(\mathbf 1\) equal to one if its condition holds and zero otherwise. Thus

\begin{equation}\label{local}
\begin{aligned}v_f&=\tfrac12\log\frac{V_L+V_R}{2\overline V},\qquad w_f=\tfrac12(b_L+b_R),\\ w_{1f}&=\mathbf 1_{\{w_f=1/2\}},\qquad w_{2f}=\mathbf 1_{\{w_f=1\}} .\end{aligned}
\end{equation}
For an exact rectangular pair \(a_f=-v_f\). Cell shape can break this identity on general quadrilaterals, so we include both functions. In the product with \(z\), we subtract the interior-face mean \(\overline v\) from \(v\) to remove the contribution \(\overline v z\) already represented by \(z\). Table \ref{dictionary} lists the resulting set \(\mathcal D\) of 17 candidates. Products are formed before normalization. The restriction to these low-order terms is a modelling choice. Symmetry alone would also admit products such as \(Dz\) and \(gp\).

\begin{table}[!htbp]
\caption{Candidate functions for the logarithmic correction in Eq. \eqref{logform}. Face subscripts are omitted.}\label{dictionary}
\centering\setlength{\tabcolsep}{4pt}
\small
\begin{tabular}{@{}llr@{}}
\toprule
Geometric information & Functions before normalization & Count \\
\midrule
Face orientation & \(z,\ z^2\) & 2 \\
Energy ratio & \(a,\ az\) & 2 \\
Area contrast & \(g,\ gz\) & 2 \\
Nonparallel edges & \(p,\ pz,\ D\) & 3 \\
Relative cell size & \(v,\ (v-\overline v)z\) & 2 \\
Boundary adjacency & \(w,\ wz,\ w_1,\ w_1z,\ w_2,\ w_2z\) & 6 \\
\bottomrule
\end{tabular}
\end{table}
The candidates need not be linearly independent. In particular,

\begin{equation}\label{redundancy}
w=\tfrac12 w_1+w_2,\qquad wz=\tfrac12 w_1z+w_2z .
\end{equation}
Including \(w\) allows a response proportional to the number of boundary cells with a single coefficient. Using \(w_1,w_2\) instead allows separate responses for one and two boundary cells at the cost of two coefficients. When all three values of \(w\) occur, replacing a unit coefficient of the normalized \(w\) in this way costs \(1/2+1=3/2\) in the sum of absolute coefficients, up to an irrelevant constant in \(y\). We therefore count nonzero coefficients in the specified normalized set, rather than the dimension of its span.

\subsection{Wall-shear error at prescribed and computed means}
Changing a face weight affects the reconstructed wall gradient at fixed cell averages. It also modifies the numerical fluxes and hence the cell averages of the steady solution. To distinguish these two effects we apply the same reconstruction to the analytical and computed averages of a laminar flow.

Fix a mesh, the boundary data and positive weights \(\beta\). Denote the exact and computed arrays of cell averages by \(m^\star\) and \(m_\beta\), respectively. For any admissible means \(m\), let \(\tau_\beta(m)\) collect the reconstructed tangential viscous tractions at the wall quadrature points, indexed by \(q\). Let \(\tau_q^\star\) be the reference value and \(\omega_q>0\) the quadrature weight including the physical face length. Assume \(\sum_q\omega_q(\tau_q^\star)^2>0\). For two real arrays \(a,b\) on these points define the inner product \(\langle a,b\rangle_\omega\) and the norm \(\|a\|_\omega\) by

\begin{equation}\label{norm}
\langle a,b\rangle_\omega=\frac{\sum_q\omega_q a_q b_q}{\sum_q\omega_q(\tau_q^\star)^2},\qquad \|a\|_\omega^2=\langle a,a\rangle_\omega .
\end{equation}
Write \(\tau^\star\) for the array of all reference values. Denote by \(e_0\) the reconstruction error at exact averages, by \(e_c\) the increment from using computed averages and by \(h\) the final error. Then

\begin{equation}\label{pieces}
\begin{aligned} e_0&=\tau_\beta(m^\star)-\tau^\star,\\ e_c&=\tau_\beta(m_\beta)-\tau_\beta(m^\star),\qquad h=e_0+e_c.\end{aligned}
\end{equation}
Let \(t\in[0,1]\) be the fraction of the change in the means included in an interpolation \(m(t)=(1-t)m^\star+t m_\beta\). Define the corresponding wall error \(e(t)=\tau_\beta(m(t))-\tau^\star\). The parameter \(t\) is dimensionless and independent of physical time. Different reconstructions generally give different \(m(t)\) at the same \(t>0\).

\mystatement{Proposition 2}If the constrained reconstruction equations are consistent at both endpoints and every element of their homogeneous null space gives zero wall output, then \(e(t)=e_0+t e_c\) throughout the interval.

\mystatement{Proof}Let \(X\) collect the polynomial coefficients and constraint multipliers. Write \(K_\beta\) for the matrix of the stationarity and trace equations, \(M_\beta\) for the map from the means to their right-hand side, and \(b_\beta\) for the fixed data. The system is \(K_\beta X=M_\beta m+b_\beta\). The wall output is affine in \(X,m\), with linear maps \(T_w,M_w\) and offset \(c_w\), hence equals \(T_wX+M_wm+c_w\). If \(X_0,X_1\) are solutions at the two endpoints, their affine interpolation solves the intermediate system. The hypothesis \(\ker K_\beta\subseteq\ker T_w\) makes the output independent of the choice of solution. Substitution gives the assertion without linearizing the steady flow equations.

Denote the squared norm of \(e_0\) by \(Q_0\), twice the cross inner product by \(Q_\times\), and the squared norm of \(e_c\) by \(Q_c\). The error along the interpolation satisfies

\begin{equation}\label{interaction}
\|e(t)\|_\omega^2=\underbrace{\|e_0\|_\omega^2}_{Q_0}+t\,\underbrace{2\langle e_0,e_c\rangle_\omega}_{Q_\times}+t^2\underbrace{\|e_c\|_\omega^2}_{Q_c}.
\end{equation}
The cross term \(Q_\times\) is negative for partial cancellation and positive for reinforcement. A small error at \(t=1\) may thus reflect a particular cancellation between two large contributions. We compare errors throughout the interval, including \(t=0\) where the cell averages are exact. This comparison requires only three wall inner products per reconstruction. No intermediate flow solves are needed.

\subsection{Common first-order decrease in wall-shear error}
We use 120 Jeffery–Hamel flows with analytical wall shear, including converging and diverging flow on the same grids~\cite{jeff,hamel,pet}. The values of \(C\) range from 1.1305 to 2.2199. Thus \(\eta=1\) in every design calculation. With a zero correction, setting \(\chi=1\) or \(\chi=0\) in Eq. \eqref{parent} recovers the face weights \(H_f\) and \(\widetilde G_f\), respectively. We perturb both starting weights for each flow. The index \(i\) labels one of these 240 combinations.

Normalize all columns of \(\mathcal D\) by Eq. \eqref{feature}. Let \(d\) be a coefficient direction with entries \(d_j\) and norm \(\|d\|_1=\sum_{j\in\mathcal D}|d_j|\leq1\). Denote the step along this direction by \(\varepsilon\) and the unbounded face increment by \(y_f(d)=\sum_{j\in\mathcal D}d_j\phi_{fj}\). Write \(y\) for the array of these increments. Since \(|y_f(d)|\leq1\), a step with \(|\varepsilon|\leq(\log4)/2\) satisfies

\begin{equation}\label{smallstep}
\operatorname{osc}(\varepsilon y)\leq2|\varepsilon|\leq\log 4,\qquad \Pi_{\log 4}(\varepsilon y)_f=\varepsilon y_f-\min_{f^\prime}(\varepsilon y_{f^\prime}) .
\end{equation}
The last term shifts every log weight by the same amount. In the equality-constrained laminar calculations this only rescales the objective and its constraint multipliers. The reconstructed fields and their fluxes are unchanged. Let \(\beta_{if}^{\,0}\) be the starting weight on face \(f\) of path \(i\). It suffices to differentiate the smooth perturbation \(\beta_{if}=\beta_{if}^{\,0}\exp[y_f(\theta)]\) at \(\theta=0\). This avoids differentiating the minimum in Eq. \eqref{project}.

For path \(i\) and coefficient perturbation \(\theta\), let \(e_i(t,\theta)\) be the wall error and \(Q_i(t,\theta)=\|e_i(t,\theta)\|_\omega^2\). All three coefficients in Eq. \eqref{interaction} vary with \(\theta\). The design paths satisfy \(Q_i(t,0)>0\) throughout the interval. Write \(\partial_\theta Q_i(t,0)d\) for the directional derivative along \(d\). The fractional rate of decrease \(\rho_i(t;d)\) of the error norm is

\begin{equation}\label{descentrate}
\rho_i(t;d)=-\left.\frac{\mathrm d}{\mathrm d\varepsilon}\log\sqrt{Q_i(t,\varepsilon d)}\right|_{\varepsilon=0}=-\frac{\partial_\theta Q_i(t,0)d}{2Q_i(t,0)} .
\end{equation}
On differentiable solution branches with nonsingular reduced Jacobians, we compute all three coefficient derivatives by discrete adjoints of the reconstruction and steady flow equations~\cite{adj,adjvis}. We seek a direction for which even the smallest rate over all flows, starting weights and interpolation parameters is large. This is a common descent criterion with a continuous family of constraints~\cite{fliege,sip,shapiro}.

Let \(\operatorname{supp}d=\{j\in\mathcal D:d_j\ne0\}\) be the support of \(d\), with \(|\operatorname{supp}d|\) its cardinality. The term budget \(k\) restricts this number directly, as in best subset selection~\cite{sparsel0}. For \(1\leq k\leq17\), denote the largest common first-order rate by \(\Gamma_k\),

\begin{equation}\label{firstorder}
\Gamma_k=\max_{\substack{\|d\|_1\leq 1\\|\operatorname{supp}d|\leq k}}\ \min_{\substack{1\leq i\leq240\\0\leq t\leq1}}\rho_i(t;d) .
\end{equation}
For a trial rate \(\gamma\), positivity of the unperturbed squared error gives the equivalent test

\begin{equation}\label{quadraticrate}
\rho_i(t;d)\geq\gamma\quad\Longleftrightarrow\quad-\partial_\theta Q_i(t,0)d-2\gamma Q_i(t,0)\geq0 .
\end{equation}
The expression on the right is quadratic in \(t\). For a fixed direction we check the endpoints and any interior minimum. The resulting bound on \(\Gamma_k\) concerns only the 240 design paths with \(\eta=1\). Grids with \(\eta<1\) require separate assessment. The supplementary material describes the bounds over all admissible choices of the functions.

\subsection{Minimum number of correction terms}
We choose the number of terms in two steps. Requiring only \(\Gamma_k>0\) gives a minimum of six terms, but the best six retain just 3.88\% of \(\Gamma_{17}\) (supplementary material). To avoid a direction with very slow decrease we prescribe a retention fraction of 90\% and seek the smallest \(k\) with \(\Gamma_k\geq0.9\Gamma_{17}\). This fraction measures the first-order rate retained at the starting weights. The actual change in wall shear is assessed at finite amplitude.

\mystatement{Theorem 1}For the 240-row sensitivity table with the normalization of Eq. \eqref{feature} and rounding to multiples of \(10^{-12}\) as specified in the supplementary material, \(\Gamma_8<0.9\Gamma_{17}<\Gamma_9\). The smallest admissible number of terms is nine. Among the nine-term subsets of \(\mathcal D\), a unique set, denoted by \(J_9\), attains \(\Gamma_9\). It is

\begin{equation}\label{support}
J_9=\{z,g,gz,p,pz,D,w,wz,w_2z\}.
\end{equation}
\mystatement{Proof}Positive combinations of the sensitivity inequalities give \(\Gamma_8\leq0.00706\) and \(\Gamma_{17}\leq0.00877\). A feasible direction on \(J_9\) gives \(\Gamma_9\geq0.00809430782931\). By monotonicity, \(0.9\Gamma_{17}\geq0.9\Gamma_9>0.00706\), while \(0.9\Gamma_{17}\leq0.007893<\Gamma_9\). These threshold bounds were checked with the Lean 4.24.0 kernel~\cite{lean}. Separate rational certificates bound every other nine-term set below 0.008077, which proves uniqueness of the maximizing set.

The choice of nine terms is insensitive to modest changes in the target fraction. Denote the target fraction by \(r\). For every \(0.88\leq r\leq0.92\), the same bounds give

\begin{equation}\label{retention}
\begin{aligned}\Gamma_8 &\leq 0.00706 < 0.88\,\Gamma_9 \leq r\Gamma_{17},\\ r\Gamma_{17} &\leq 0.92\times0.00877 < 0.00809430782931 \leq\Gamma_9 .\end{aligned}
\end{equation}
The sharper bounds in the supplementary material show that the best eight and nine terms retain 80.48\% and 92.34\% of \(\Gamma_{17}\), respectively. To identify which functions account for this result, we remove one candidate at a time and optimize over the remaining sixteen. Every set meeting the 90\% criterion must include \(z,g,gz,p,pz,D\). The strongest effect occurs for \(D\). On a wedge, \(p\) records the opening of the cell, whereas \(D\) vanishes on the parallel cross sections and is positive on the radial faces. Without \(D\), the remaining functions together retain only 6.14\% of \(\Gamma_{17}\).

Boundary information is also needed. Omitting all three products \(wz,w_1z,w_2z\) precludes strict common descent. Of the 24,310 nine-term sets, only two reach the 90\% target. They share the six functions above and \(w,wz\). The last term is \(w_2z\) in \(J_9\) and \(w_1z\) in the other set. The former gives the higher rate. The energy ratio \(a\) enters the reference weight through Eq. \eqref{blend} even though it is absent from \(J_9\).

The term count is specific to the normalization and coefficient constraint. For example, replacing the mesh-specific denominators in Eq. \eqref{feature} by common denominators over the design set changes the minimum count at 90\% to eight (supplementary material). We use the mesh-specific definition throughout so that the weight can be evaluated on a new mesh from its geometry alone.

\subsection{Calibration at finite amplitude}
We now fix \(J=J_9\) in Eq. \eqref{logform}. Each trial applies the range limit and solves the flow equations again. At fixed OW, write \(e_b(t)\) for the error along the path associated with a geometric rule \(b\), and \(E_b(t)=\|e_b(t)\|_\omega\) for its norm. Denote the rule with weights \(\widetilde G_f\) by G. Define \(R_b(t)\) as the ratio to the smaller of the two starting errors at the same \(t\),

\begin{equation}\label{ratio}
R_b(t)=\frac{E_b(t)}{\min\{E_H(t),E_G(t)\}} .
\end{equation}
Let \(\mathcal I\) be the set of 28 calibration flows and \(|\mathcal I|\) its size. Here \(i\) indexes flows, with the two starting errors combined in \(R_{\beta,i}\). Collect the nine coefficients \(\theta_j\) and the exponent \(\chi\) in a ten-dimensional parameter vector \(v_\beta\) with Euclidean norm \(\|v_\beta\|_2\). Set \(\ell_i(t)=\log R_{\beta,i}(t)\) and choose \(c=1.5\) as a soft tolerance for the pathwise ratio. Over \(i\in\mathcal I\) and \(0\leq t\leq1\), the objective \(\mathcal L_c\) is

\begin{equation}\label{loss}
\begin{aligned} \mathcal L_c(v_\beta)&=\max\left\{\max_i\ell_i(1),\ \max_{i,t}\ell_i(t)-\log c\right\}\\ &\quad+\frac{0.05}{|\mathcal I|}\sum_{i\in\mathcal I}\ell_i(1)+0.006\|v_\beta\|_2^2 .\end{aligned}
\end{equation}
The first maximum measures the largest log ratio at the computed averages. The second penalizes large ratios along the interpolation. The last two terms control the mean log ratio and coefficient magnitude. We retain the best recorded trial over the calibration set. The theorem establishes optimality of the selected set for the stated first-order problem. The finite-amplitude coefficients are a numerical fit with no guarantee of global optimality.

\subsection{Final geometric weight and its evaluation}
Substituting Eq. \eqref{parent} and the selected functions in Eq. \eqref{support} into Eq. \eqref{logform} gives the geometric weight S. The same coefficients in Table \ref{coefs} are used on every mesh.

\begin{equation}\label{deployed}
\boxed{\begin{aligned}\beta_f&=(R_f^{\,g})^{1-\eta}\!\left(H_f^\chi\widetilde G_f^{\,1-\chi}\right)^\eta\exp\!\left[\eta\,\Pi_{\log 4}(y)_f\right],\\ y_f&=\sum_{j\in J_9}\theta_j\phi_{fj} .\end{aligned}}
\end{equation}
\begin{table}[!htbp]
\caption{Fixed coefficients of S. Each function labels the coefficient of its normalized value in Eq. \eqref{deployed}. The exponent \(\chi\) enters Eq. \eqref{parent}. Values are rounded to twelve decimal places.}\label{coefs}
\centering\setlength{\tabcolsep}{4pt}
\small
\begin{tabular}{@{}lrlr@{}}
\toprule
Quantity & Value & Quantity & Value \\
\midrule
\(z\) & \(0.017361375847\) & \(D\) & \(-0.368246922838\) \\
\(g\) & \(0.114566984996\) & \(w\) & \(-0.128687248035\) \\
\(gz\) & \(0.240824200215\) & \(wz\) & \(0.158706315616\) \\
\(p\) & \(0.164661251790\) & \(w_2z\) & \(0.333939002326\) \\
\(pz\) & \(0.324383461829\) & \(\chi\) & \(0.151743899515\) \\
\bottomrule
\end{tabular}
\end{table}
For a fixed mesh the computation is performed once. Compute \(H_f,\widetilde G_f\) and the shape variables, evaluate \(\eta\) and \(B_f\), then apply Eqs. \eqref{feature} and \eqref{deployed}. The extrema and the sums defining \(C\) and \(\Omega\) refer to the entire reconstruction mesh, including all partitions in a parallel calculation. The two airfoil strips are treated as separate meshes. The multiplier of the physical line integral is \(\beta_f/S_f\).

\FloatBarrier
\section{Numerical results and discussion}\label{results}
We compare the four schemes on the same grid for each flow, with the coefficients of S fixed at the values in Table \ref{coefs}. The wedge, annulus and flat plate span three regimes of Eq. \eqref{logform}, with \(\eta=1\), \(\eta\simeq0.349\) and \(\eta=0\), respectively. The analytical solutions for converging Jeffery–Hamel flow and circular Couette flow allow the two contributions in Eq. \eqref{pieces} to be evaluated separately. We then examine turbulent skin friction in a coupled flat-plate calculation and in reconstruction from a prescribed airfoil velocity field.

OpenAI Codex (GPT-6, OpenAI) assisted with the mathematical derivations and numerical verification, including test design, programming, analysis and plotting. The face weights are evaluated from the mesh and the coefficients in Table~\ref{coefs}. The tables and plots report numerical calculations. The accompanying scripts recompute wall-error measures from the tabulated samples and check the support bounds against the stored sensitivities.

\subsection{Reference schemes and laminar flow discretization}
We label each scheme in Table \ref{orders} by its derivative weights followed by its geometric rule. HW denotes the spectral derivative weights of Huang et al. and PW the Taylor factors used by Pan et al.~\cite{huang,pan}. Because \(W_m\) multiplies a squared jump in Eq. \eqref{functional}, a coefficient applied to a jump before squaring enters the table as its square. HW+H uses the square-root rule and PW+P the inverse centroid-distance multiplier in the physical line integral. The four schemes share the same Cartesian reconstruction. Comparing OW+H with OW+S isolates the effect of the geometric rule.

\begin{table}[!htbp]
\caption{Derivative coefficients and multipliers of the face average. \(W_0=1\). The OW entries are rounded for display. The full values are supplied with the implementation.}\label{orders}
\centering\setlength{\tabcolsep}{4pt}
\footnotesize
\begin{tabular}{@{}lrrrr@{}}
\toprule
Scheme & \(W_1\) & \(W_2\) & \(W_3\) & \(\beta_f\) \\
\midrule
HW+H & \(0.5295^2\) & \(0.2117^2\) & \(0.2117^2\) & \(H_f\) \\
PW+P & 1 & \(1/4\) & \(1/36\) & \(P_f\) \\
OW+H & 0.2103789553 & 0.0193237463 & 0.002801055625 & \(H_f\) \\
OW+S & 0.2103789553 & 0.0193237463 & 0.002801055625 & Eq. \eqref{deployed} \\
\bottomrule
\end{tabular}
\end{table}
For the two laminar problems we solve the steady incompressible equations at unit density and constant kinematic viscosity \(\nu\). Let \(P\) be the pressure field, \(\otimes\) the tensor product and \(\Delta\) the componentwise Laplacian. With \(\nabla\cdot\) denoting divergence, the equations are

\begin{equation}\label{steady}
\nabla\cdot u=0,\qquad \nabla\cdot(u\otimes u)+\nabla P-\nu\Delta u=0.
\end{equation}
Both velocity components and pressure use the same weights. Velocity traces enter as equality constraints, with no pressure trace imposed. Four Gauss points per straight edge integrate the polynomials in Eq. \eqref{functional} exactly. We use Eq. \eqref{traction} for both the analytical and reconstructed stresses. When reporting the friction exerted on a solid, we reverse the normal.

The unknowns are the cell means of both velocity components and pressure, the reconstruction coefficients and the constraint multipliers. We solve their equations simultaneously. This choice ensures that changes in the means contribute to the shear error. On an interior face \(f\), write \(\{v\}=(v_L+v_R)/2\) for the arithmetic average of two traces. Evaluate the normal derivative \(\partial_{n_f}\) along the same normal \(n_f\) on both sides. Then the mass flux \(f_m\) and momentum flux \(f_u\) per unit length are

\begin{equation}\label{flux}
\begin{aligned}f_m&=\{u\}\cdot n_f+\frac{d_{n,f}}{4\nu}[P]_f ,\\ f_u&=f_m\{u\}+\{P\}n_f+\nu\left(\frac{[u]_f}{d_{n,f}}-\{\partial_{n_f} u\}\right) .\end{aligned}
\end{equation}
Collocated schemes require a coupling between pressure and mass flux to control spurious pressure modes~\cite{rhie,stokes}. For this comparison we use the pressure jump in Eq. \eqref{flux}. Its coefficient, the viscous jump term and the quadrature are held fixed in the laminar comparisons. A face contributes equal and opposite fluxes to its two neighbors. At a boundary we use the prescribed velocity, the interior pressure and the one-sided normal derivative. Let \(P_K\) denote the pressure average in cell \(K\). A multiplier on cell area in the mass equations accompanies the constraint \(\sum_K V_K P_K=0\). We check the mass residual with this multiplier removed.

Each laminar calculation starts with the Stokes problem. Newton steps use sparse factorization with row and column scaling. The step is halved if the residual fails to decrease sufficiently. If necessary, we increase the convection coefficient in stages from zero to one. The stopping target is \(10^{-12}\) for the Euclidean norm of the assembled residual. A stagnating solve is accepted only below \(2\times10^{-11}\). The velocity and pressure errors are area-weighted relative norms of cell means, with both velocity components included.

For the analytical flows we report the relative shear error \(E=\|h\|_\omega\) at the computed means. For a single wall segment \(\ell\), restrict both sums in Eq. \eqref{norm} to that segment to obtain \(E_\ell\). Reported reductions use the norm itself.

\subsection{Converging Jeffery–Hamel flow}
The Jeffery–Hamel similarity solution describes radial viscous flow between two rays~\cite{jeff,hamel,wedge}. Let \(\alpha\) be the half-angle in radians. We use the portion \(1\leq x\leq2\), \(|y|\leq x\tan\alpha\) and impose the similarity data at both open ends. In polar coordinates about the apex, \(r\) is the radius and \(\vartheta\) is the angle from the positive \(x\) axis. Define \(\xi=\vartheta/\alpha\). Use the distance of the centerline point at \(x=1\) from the apex and the speed there as reference scales. The signed radial velocity \(U\) at that point is \(+1\) for diverging flow and \(-1\) for converging flow. The Reynolds number is \(Re=|U|/\nu\) in these units.

Let \(u_r,u_\vartheta\) be the radial and azimuthal velocity components and let \(F\) be the normalized radial profile. The constant \(C_0\) arises from angular integration of the momentum equations and is fixed by the profile boundary conditions. The additive pressure constant \(P_0\) sets the area mean of pressure to zero. The solution is

\begin{equation}\label{solution}
u_r=\frac{U F(\xi)}{r},\quad u_\vartheta=0,\quad P=\frac{\nu U}{r^2}\left(2F-\frac{C_0}{2\alpha^2}\right)+P_0 .
\end{equation}
Primes denote derivatives with respect to \(\xi\). Substitution into Eq. \eqref{steady} gives the boundary value problem on \(0\leq\xi\leq1\),

\begin{equation}\label{jeffery}
F^{\prime\prime}+4\alpha^2 F+\frac{\alpha^2 U}{\nu}F^2=C_0,\qquad F(0)=1,\quad F^\prime(0)=F(1)=0.
\end{equation}
We select the nonnegative, monotone half-profile by shooting for \(C_0\), then reflect it about the centerline. With the tangent directed away from the apex and the normal pointing out of the fluid, both no-slip walls have the same signed reference shear \(\tau^\star=\nu U F^\prime(1)/(\alpha r^2)\). The measured norm combines both walls.

Use \(n\) cells in each direction and index axial and transverse nodes by \(i,j=0,\ldots,n\), respectively. The axial fraction is \(\zeta_i=i/n\). Let \(\gamma>0\) be the transverse stretching parameter and let \(R\) be the ratio at \(x=1\) of the first wall-edge length to the normal distance of the first off-wall vertex. The Cartesian coordinates \(x_i,y_{ij}\) of a node are

\begin{equation}\label{grid}
x_i=1+\zeta_i,\qquad y_{ij}=x_i\tan\alpha\,\frac{\tanh[\gamma(2j/n-1)]}{\tanh\gamma}.
\end{equation}
For a prescribed \(R\) we determine \(\gamma\) by setting the first increment of the normalized hyperbolic tangent to \(1/(nR\sin\alpha\cos\alpha)\).

On the two open ends of the wedge we prescribe a cubic velocity trace on each segment. It matches both endpoint values and the zeroth and first moments of the similarity solution, evaluated by 16-point Gauss quadrature. Both rays have zero velocity. We impose four Gauss values per edge and velocity component. In a corner cell we omit the open-edge Gauss condition nearest the wall. The wall already fixes the common endpoint, which together with the other three Gauss values determines the open-edge cubic. With both tangents directed away from the apex, the combined shear error uses the tangential projection of \(\nu\partial_n u\) along the two rays. The remaining contribution from the symmetric viscous stress vanishes because the wall trace is identically zero.

We consider a converging flow with half-angle \(\alpha=9^\circ\), \(Re=23\) and \(U=-1\). The \(50\times50\) grid has uniform axial spacing and a prescribed stretch \(R=224\) at \(x=1\). As the flow approaches the apex, the speed increases as \(1/r\) along each ray and the wall shear magnitude as \(1/r^2\). The shear thus changes by a factor of four along each wall of the computational domain.

\begin{figure}[!htbp]
\centering
\includegraphics[width=1.0\linewidth]{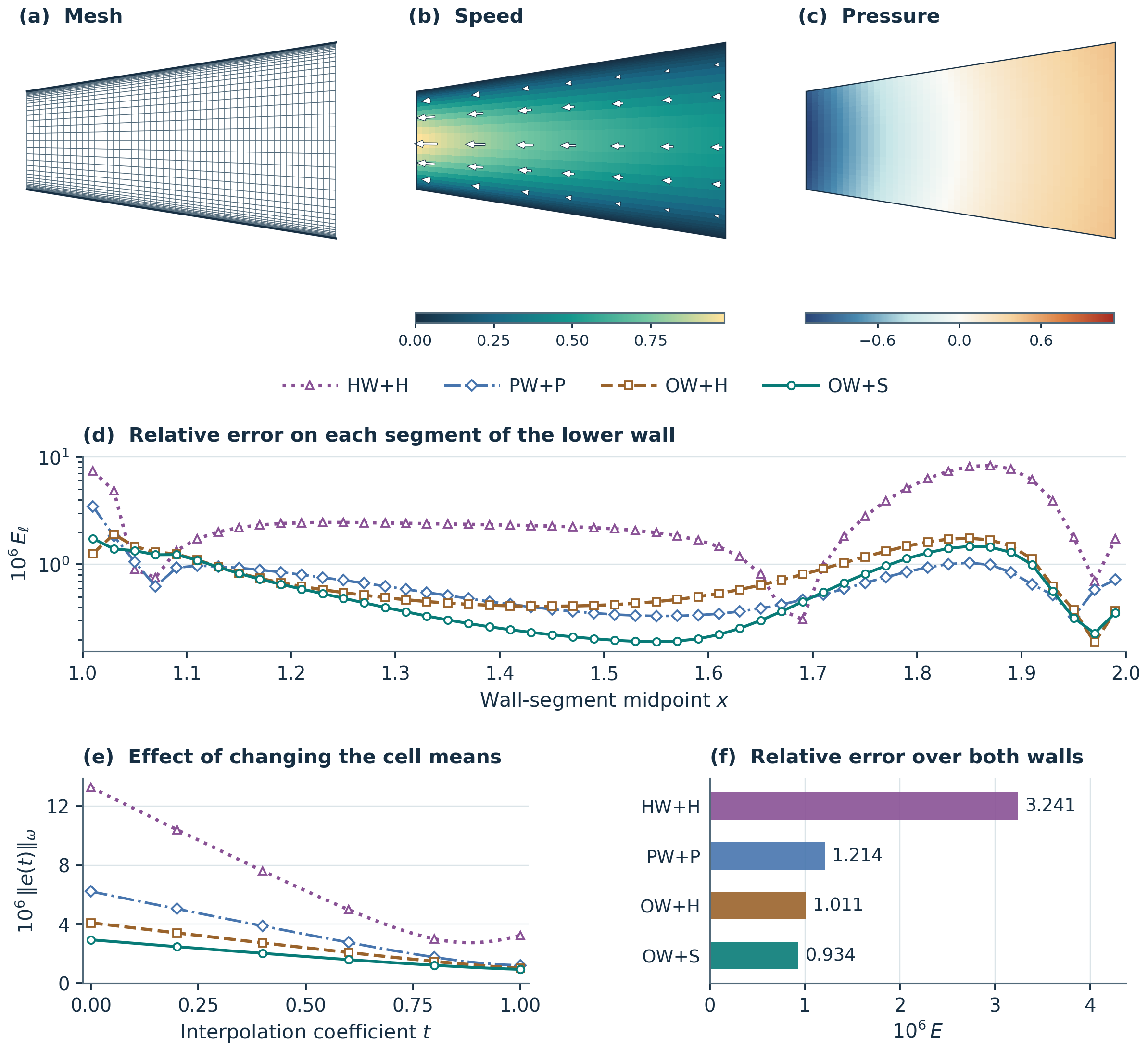}
\caption{Converging Jeffery–Hamel flow at \(Re=23\). (a) Physical grid. (b,c) Magnitude of the cell-average velocity and cell-average pressure for OW+S. Arrows indicate velocity. (d) Relative error \(E_\ell\) on each lower-wall segment \(\ell\), plotted at the midpoint coordinate \(x\). (e) Two-wall norm \(\|e(t)\|_\omega\) versus the interpolation fraction \(t\) from exact to computed means. (f) Two-wall error \(E\) at \(t=1\). Panels (d–f) show errors multiplied by \(10^6\).}\label{case_wedge}
\end{figure}
On the lower wall, OW+S gives the smallest segment error throughout \(1.12\leq x\leq1.68\) (Fig. \ref{case_wedge}d). The curves cross near the ends. The maximum segment error over the entire lower wall decreases from \(1.9083\times10^{-6}\) for OW+H to \(1.7407\times10^{-6}\) for OW+S. This is the smallest peak among the four schemes.

The advantage is already present with exact cell averages. At \(t=0\) in Fig. \ref{case_wedge}e, replacing H by S reduces the two-wall error from \(4.0875\times10^{-6}\) to \(2.9374\times10^{-6}\). The gap narrows as the computed averages are introduced. At \(t=1\), OW+S retains the smallest two-wall error, \(9.3393\times10^{-7}\) (Fig. \ref{case_wedge}f). The reductions relative to HW+H, PW+P and OW+H are 71.18\%, 23.06\% and 7.60\%, respectively. The last comparison holds the derivative weights fixed.

\subsection{Circular Couette flow on a graded annulus}
\begin{figure}[!htbp]
\centering
\includegraphics[width=1.0\linewidth]{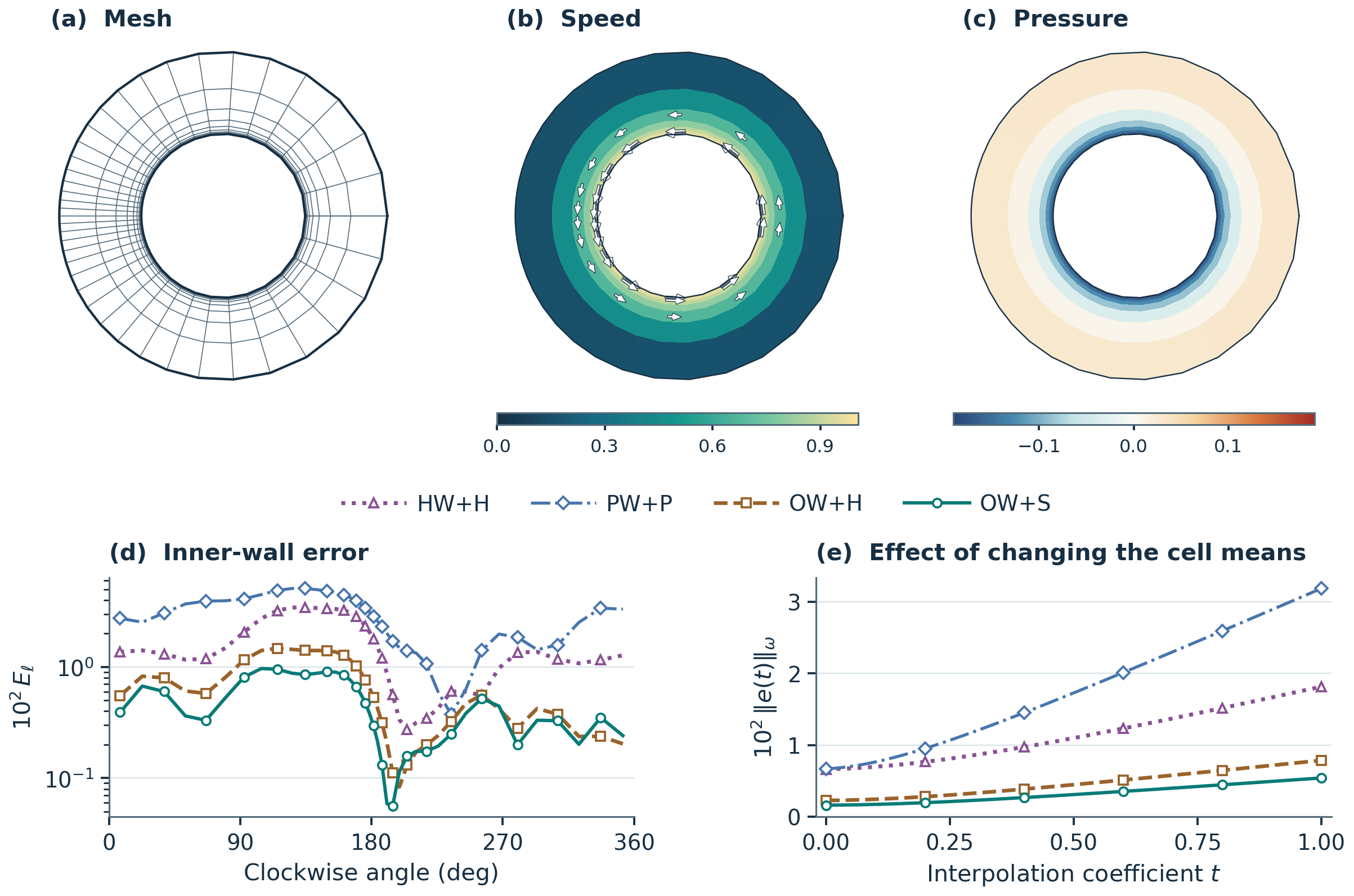}
\caption{Circular Couette flow on a polygonal annulus. (a) Physical grid. (b,c) Magnitude of the cell-average velocity and cell-average pressure for OW+S. (d) Relative error \(E_\ell\) on each inner chord \(\ell\), plotted at the clockwise angle of its midpoint from the positive \(x\) axis. (e) Inner-wall norm \(\|e(t)\|_\omega\) versus the interpolation fraction \(t\). The errors in (d,e) are multiplied by \(10^2\).}\label{case_ring}
\end{figure}

We restrict the circular Couette solution to the polygonal domain in Fig. \ref{case_ring}(a)~\cite{taylor}. Let \(\boldsymbol{x}=(x,y)\) be position relative to the center and let \(r=|\boldsymbol{x}|\). In this example \(A,B\) are the constants in the azimuthal velocity \(Ar+B/r\). Unit speed at \(r=1\) and zero speed at \(r=2\) give \(A=-1/3\) and \(B=4/3\). With \(\nu=0.01\) and \(P_0\) chosen for zero area-average pressure on the polygonal domain, the fields are

\begin{equation}\label{couette}
u=(A+B/r^2)(-y,x),\qquad P=\tfrac12 A^2 r^2+AB\log(r^2)-\frac{B^2}{2r^2}+P_0 .
\end{equation}
The analytic velocity is imposed at the four Gauss nodes on each chord. The exact velocity on a chord can have a nonzero normal component. Shear is measured on the same chord against the same normal and the counterclockwise tangent. We use the tangential component of \(\nu(\nabla u+\nabla u^{\mathsf T})n\), taking the inner boundary as the primary observable and retaining the outer boundary separately. The comparison thus avoids evaluating reference values on a different, circular geometry.

Let \(n=40\) and \(m=12\) be the angular and radial cell counts. To vary the angular spacing, we prescribe an amplitude \(\delta=0.70\) and introduce uniformly spaced auxiliary angles \(s_j=2\pi j/n\), \(j=0,\ldots,n\). The physical node angles are \(\vartheta_j=-(s_j+\delta\sin s_j)\). Let \(R=224\) be the nominal stretching ratio based on the uniform angular increment. The radii \(r_i\), \(i=0,\ldots,m\), increase from \(r_0=1\) to \(r_m=2\) in a geometric progression of increments with \(r_1-r_0=2\tan(\pi/n)/R\). The corresponding local ratio \(2\tan(|\vartheta_{j+1}-\vartheta_j|/2)/(r_1-r_0)\) ranges from 67.7 to 381.6.

This mesh gives \(\eta=0.3493\). Both the grading rule in Eq. \eqref{parentgrade} and the correction fitted on wedges contribute to the weight. All coefficients in Table \ref{coefs} remain fixed.

The larger local errors between \(90^\circ\) and \(180^\circ\) decrease when H is replaced by S (Fig. \ref{case_ring}d). On the inner wall, \(E\) decreases from \(7.8601\times10^{-3}\) to \(5.3997\times10^{-3}\) at fixed OW. This is a reduction of 31.30\%, compared with 70.26\% when HW+H is the baseline. The outer-wall error also decreases, from \(4.9614\times10^{-2}\) to \(3.4967\times10^{-2}\) at fixed OW.

\begin{table}[!htbp]
\caption{Decomposition of the squared wall-shear error in Eq. \eqref{interaction} at \(t=1\). Entries are multiplied by \(10^{12}\) for the wedge and by \(10^6\) for the inner wall of the annulus.}\label{budget}
\centering\setlength{\tabcolsep}{4pt}
\footnotesize
\begin{tabular}{@{}lrrrrr@{}}
\toprule
Flow & Scheme & \(Q_0\) & \(Q_\times\) & \(Q_c\) & \(E^2\) \\
\midrule
Wedge & OW+H & 16.708 & -28.114 & 12.428 & 1.022 \\
Wedge & OW+S & 8.628 & -13.752 & 5.996 & 0.872 \\
Annulus & OW+H & 5.088 & 2.582 & 54.110 & 61.781 \\
Annulus & OW+S & 2.558 & 1.115 & 25.484 & 29.157 \\
\bottomrule
\end{tabular}
\end{table}
In Fig. \ref{case_ring}e the gap between the two OW curves widens as \(t\) approaches unity. The decrease in \(Q_c\) accounts for 87.7\% of the decrease in the squared error. Both the computed averages and the operator acting on their errors enter \(Q_c\). We separate their contributions by holding each of them fixed in turn.

The two gaps evolve differently because the cross term \(Q_\times\) has opposite signs in the two flows (Table \ref{budget}). In the wedge, the error induced by the computed averages partially cancels the reconstruction error at the exact averages. This cancellation is stronger for H, which narrows the gap between H and S. In the annulus the two errors reinforce each other. For both grids the squared error difference remains positive throughout \(0\leq t\leq1\), as checked in the supplementary material.

\subsection{Wall shear at exchanged cell averages}
We reconstruct both sets of computed velocity averages with each geometric rule, keeping the mesh, derivative weights OW and boundary traces fixed. For \(a,b\in\{\mathrm H,\mathrm S\}\), let \(m_b\) be the steady means obtained with \(b\) and \(\tau_a\) the wall-traction operator using \(a\). The relative error \(E_{a\mid b}\) identifies the reconstruction by the first index and the source of the means by the second,

\begin{equation}\label{exchange}
E_{a\mid b}=\|\tau_a(m_b)-\tau^\star\|_\omega,\qquad a,b\in\{\mathrm H,\mathrm S\}.
\end{equation}
\begin{table}[!htbp]
\caption{Relative shear error with each set of averages held fixed. The first pair of columns uses \(m_{\mathrm H}\) and the second uses \(m_{\mathrm S}\). Values are multiplied by \(10^6\) on the two wedge walls and by \(10^3\) on the inner polygon.}\label{swap}
\centering\setlength{\tabcolsep}{4pt}
\small
\begin{tabular}{@{}lrrrr@{}}
\toprule
Flow & \(E_{\mathrm H\mid H}\) & \(E_{\mathrm S\mid H}\) & \(E_{\mathrm H\mid S}\) & \(E_{\mathrm S\mid S}\) \\
\midrule
Wedge & 1.01076 & 1.32914 & 2.01700 & 0.93393 \\
Annulus & 7.86009 & 7.66565 & 5.65360 & 5.39972 \\
\bottomrule
\end{tabular}
\end{table}
Table \ref{swap} quantifies the interaction between reconstruction and computed means. In the wedge, changing the reconstruction from H to S reduces the error by 53.70\% at \(m_{\mathrm S}\). At \(m_{\mathrm H}\) the same change raises the error by 31.50\%. Both mixed combinations give larger errors than the matched pair \(E_{\mathrm S\mid S}\). In particular, applying S to the solution obtained with H does not reproduce the gain in Fig. \ref{case_wedge}f.

In the annulus the two effects are easier to separate. Switching the reconstruction to S reduces the error by 2.47\% at \(m_{\mathrm H}\) and 4.49\% at \(m_{\mathrm S}\). Exchanging \(m_{\mathrm H}\) for \(m_{\mathrm S}\) has a larger effect, reducing the error by 28.07\% with H and 29.56\% with S. The supplementary material examines the dependence on resolution.

\subsection{Turbulent boundary layer on a flat plate}
In the flat-plate boundary layer, the reconstruction enters both the mean-flow equations and the turbulence transport equation. We solve the coupled system for each combination of weights and compare the resulting skin-friction distributions.

Let \(\rho_\infty\) and \(U_\infty\) be the freestream density and speed. Write \(n_w\) for the unit wall normal pointing into the fluid and \(\boldsymbol{t}\) for the downstream unit tangent. The traction exerted by the fluid on the body in the direction of \(\boldsymbol{t}\) is denoted by \(\tau_{w,t}\). We compare the skin-friction coefficient \(C_f\) with a reference \(C_{f,r}\). Let \(i\) index wall quadrature points, with weights \(w_i>0\) that include the length of the corresponding segment. The subscript \(i\) denotes evaluation at that point. On a comparison interval with a nonzero reference norm, the relative discrepancy is \(E_f\), defined along with \(C_f\) by

\begin{equation}\label{cfrans}
C_f=\frac{2\tau_{w,t}}{\rho_\infty U_\infty^2},\qquad E_f=\left[\frac{\sum_i w_i(C_{f,i}-C_{f,r,i})^2}{\sum_i w_i C_{f,r,i}^2}\right]^{1/2}.
\end{equation}
The normalization by the reference norm over the interval avoids division by the shear at individual points, including isolated zeros.

We solve the two-dimensional compressible Reynolds-averaged Navier–Stokes (RANS) equations with the Spalart–Allmaras (SA) model~\cite{samodel,tmrsa}. The freestream Mach number is 0.2 and the Reynolds number per unit length is \(5\times10^6\). The domain is \([-0.5,3]\times[0,1]\). The lower boundary is a symmetry line upstream of \(x=0\) and an adiabatic no-slip wall downstream. The other three boundaries use characteristic far-field conditions. The \(142\times96\) cells include 120 wall faces. The first layer is \(4\times10^{-6}\) thick. In the first cell at \(x=0.97008\) the ratio of wall length to cell height is \(2.38\times10^4\).

Each scheme starts from the same archived averages and advances its own flow field. The interior terms in Eq. \eqref{functional} act on four conservative flow variables and the transported SA variable. Boundary penalties remain fixed. Thus changing the interior weights can change their strength relative to the boundary as well as their distribution among faces. On the rectangular grid \(D_f=0\), so Eq. \eqref{deployed} reduces to \(R_f^{\,g}\) from Eq. \eqref{parentgrade}. This experiment tests the grading rule without the nine-term correction.

Persistent oscillations in the turbulence variable motivated the same selective frequency damping step in all four runs after 40,000 updates~\cite{sfd}. At iteration 112,000 all four runs satisfied the two-window drift and residual criteria in the supplementary material. We obtain \(C_f\) from the viscous wall flux.

The reference data are the zero-pressure-gradient flat-plate solutions from the Computational Fluids Laboratory 3-Dimensional (CFL3D) and Fully Unstructured Navier–Stokes 3D (FUN3D) solvers~\cite{cflcode,funcode}. They come from the \(545\times385\) point grid published for turbulence-model verification by the Turbulence Modeling Resource~\cite{resref,tmrplate}. Multi-code grid-convergence studies provide context for comparisons to these discrete reference solutions~\cite{gridref}. Each reference supplies its own denominator in the friction discrepancy.

The reference plate ends at \(x=2\) and the present plate at \(x=3\). To reduce sensitivity to the leading-edge singularity and the different outlet positions, we integrate over \(0.2\leq x\leq1.8\), the central 80\% of the reference plate. The supplementary material also examines narrower and wider intervals.

In the flat-plate plots, \(x\) and \(y\) are the streamwise coordinate measured from the leading edge and the distance normal to the plate. We write \(u\) for the streamwise component of mean velocity, \(\mu_t\) for the eddy dynamic viscosity and \(\mu_\infty\) for the freestream molecular dynamic viscosity.

\begin{figure}[!htbp]
\centering
\includegraphics[width=1.0\linewidth]{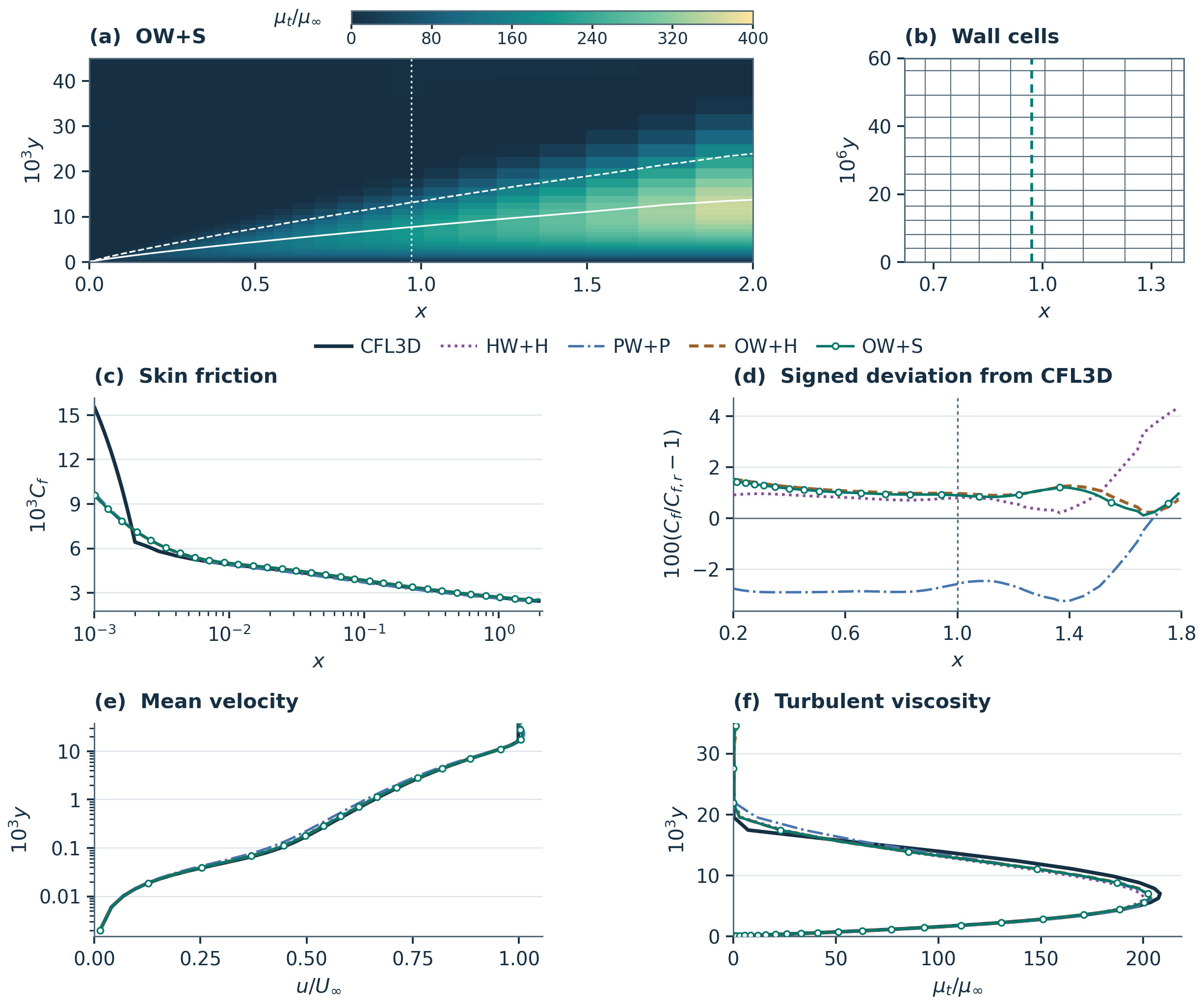}
\caption{Turbulent flat plate. (a) Eddy-viscosity ratio \(\mu_t/\mu_\infty\) for OW+S with contours of \(u/U_\infty=0.90\) (solid) and 0.98 (dashed). (b) First layers near the reference station. The vertical lines in (a,b) mark \(x=0.97008\). (c) Skin friction over the common data range. (d) Signed deviation \(100(C_f/C_{f,r}-1)\) in percent, using CFL3D as the reference. The dotted line bisects the comparison interval. (e,f) Profiles of \(u/U_\infty\) and \(\mu_t/\mu_\infty\) at \(x\simeq0.97\). The ordinate in (e) is logarithmic.}\label{ransplate}
\end{figure}
\begin{table}[!htbp]
\caption{Flat-plate skin friction over \(0.2\leq x\leq1.8\) at iteration 112000. The two middle columns give \(100E_f\) relative to the indicated reference. The last column gives the maximum relative change in the length-weighted Euclidean norm, with the final friction distribution as the reference and samples taken every 250 iterations over the last 2000 iterations.}\label{platecomparison}
\centering\setlength{\tabcolsep}{4pt}
\footnotesize
\begin{tabular}{@{}lrrr@{}}
\toprule
Scheme & CFL3D (\%) & FUN3D (\%) & Change \\
\midrule
HW+H & 1.3855 & 1.4006 & \(2.67\times10^{-5}\) \\
PW+P & 2.6800 & 2.6650 & \(4.72\times10^{-5}\) \\
OW+H & 1.0655 & 1.0832 & \(1.71\times10^{-5}\) \\
OW+S & 1.0019 & 1.0198 & \(1.67\times10^{-5}\) \\
\bottomrule
\end{tabular}
\end{table}
The velocity profiles at \(x\simeq0.97\) nearly coincide in Fig. \ref{ransplate}(e). The differences between schemes are more apparent in the downstream skin friction [Fig. \ref{ransplate}(d)]. With the derivative weights fixed at OW, the geometric weight S reduces \(E_f\) on both halves of the interval. On the downstream half, \(1\leq x\leq1.8\), the discrepancies for OW+S are 0.8624\% and 0.8707\% relative to CFL3D and FUN3D, respectively.

Over the full comparison interval, OW+S gives the smallest \(E_f\) of the four schemes for both reference solutions (Table \ref{platecomparison}). Its discrepancies are 1.0019\% for CFL3D and 1.0198\% for FUN3D, a reduction of 5.96\% and 5.85\%, respectively, from OW+H.

\subsection{Skin-friction reconstruction on an airfoil at incidence}
The curved airfoil surface introduces variations in both cell spacing and face orientation. To isolate their effect on the reconstructed wall derivative, we prescribe the velocity field from a Spalart–Allmaras computation for the National Advisory Committee for Aeronautics (NACA) 0012 airfoil at \(15^\circ\) incidence~\cite{thesis,stretch}. The freestream Mach number is 0.15. The Reynolds number is \(2.88\times10^6\) per unit length and \(2.906\times10^6\) based on the grid chord \(c=1.008930411\).

The original mixed grid has 21,142 cells and 150 wall panels on each surface. We compared several wall-normal coarsenings at fixed wall panels. The example shown retains the first two cell layers and pairs layers 3 through 24, giving \(150\times13\) quadrilaterals on each surface. This choice preserves the velocity averages closest to the wall. We project the archived, piecewise constant velocities by intersecting the source and target polygons~\cite{remap}. All four reconstructions use the same projected averages. We impose no slip on the wall and no additional data at the open edges of each strip.

For a wall panel of length \(S_f\) adjoining cell \(K\), we measure the aspect ratio as \(S_f^2/V_K\). The maximum is 3108. Equation \eqref{gate} gives \(\eta=0.0804\) on the upper surface and \(0.0793\) on the lower surface. Both the grading factor and the correction for nonparallel faces therefore enter the airfoil calculation.

On a straight no-slip panel, the tangential derivative of the normal velocity vanishes. For the velocity vector \(\boldsymbol u\), we therefore recover the shear from the derivative \(\partial_{n_w}(\boldsymbol u\cdot\boldsymbol{t})\) along the inward-pointing normal, using the molecular dynamic viscosity in the first cell of the original grid for all methods. Here \(\boldsymbol{t}\) points from nose to trailing edge on each side. Let \(\overline C_{f,i}\) be the friction coefficient averaged over panel \(i\). For Eq. \eqref{cfrans}, we use \(\overline C_{f,i}\) in place of \(C_{f,i}\), the archived panel averages as the reference and the panel lengths as \(w_i\).

In the airfoil plots, \(x\) and \(y\) are the chordwise and transverse coordinates. They are shown relative to the chord length \(c\). We denote the incidence by \(\alpha\) and the local Mach number by \(M\), the ratio of local speed to the local speed of sound.

\begin{figure}[!htbp]
\centering
\includegraphics[width=1.0\linewidth]{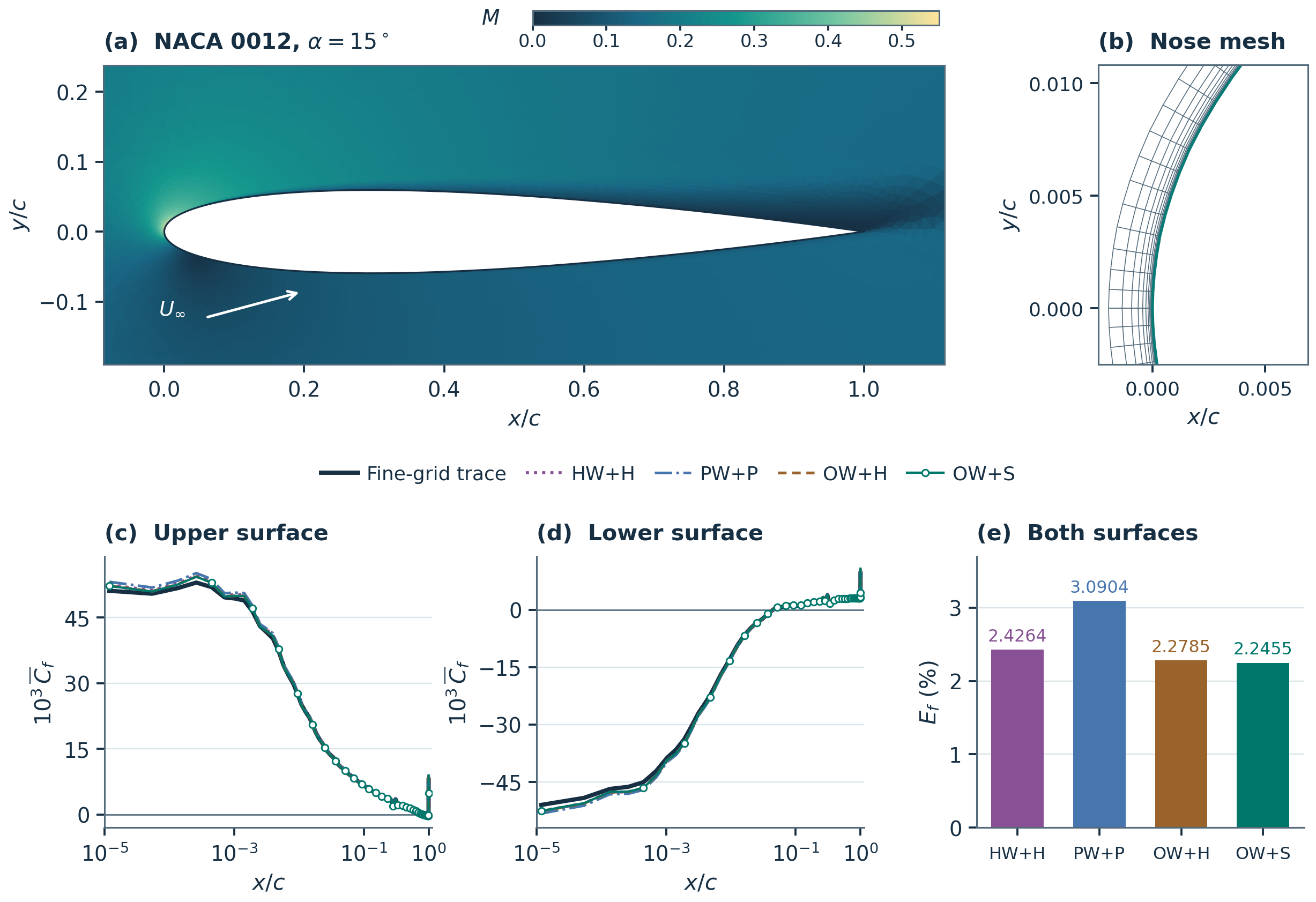}
\caption{NACA 0012 airfoil at incidence \(\alpha=15^\circ\). (a) Mach number \(M\) in the archived flow. The arrow indicates the direction of the freestream velocity, whose magnitude is \(U_\infty\). (b) Leading-edge grid with the two innermost layers retained. (c,d) Signed panel averages \(\overline C_f\) on the upper and lower surfaces. Symbols mark OW+S. (e) Relative discrepancy \(E_f\) over both surfaces using all 300 panels.}\label{ransfoil}
\end{figure}
The magnitude of \(C_f\) peaks near the leading edge on both surfaces [Figs. \ref{ransfoil}(c) and \ref{ransfoil}(d)]. At fixed OW, replacing H by S reduces \(E_f\) by 1.04\% on the upper surface and 1.69\% on the lower surface. The lower surface accounts for 72.92\% of the decrease in the length-weighted sum of squared discrepancies.

Over all 300 wall panels, \(E_f\) decreases from 2.2785\% for OW+H to 2.2455\% for OW+S, a reduction of 1.45\% [Fig. \ref{ransfoil}(e)]. The corresponding reductions from HW+H and PW+P are 7.45\% and 27.34\%. On this grid, OW+S gives the smallest discrepancy on each surface and over the entire airfoil.

\FloatBarrier
\section{Conclusions}\label{conclusions}
The minimum energy needed to sustain a difference of cell averages gives a direct interpretation of inverse-distance weighting. For two rectangular cells, the ratio of the square-root and inverse-distance weights is the square root of the mean area of the two cells. The two weights therefore yield the same reconstruction on a uniform rectangular mesh but can give different predictions on a mesh refined toward the wall.

For the entire family of weights, the short-face multiplier relative to the square-root weight approaches \(\exp(2/3)\) on increasingly elongated uniform rectangles. On general quadrilaterals the bounded logarithmic correction preserves positivity and the kernel of the constrained reconstruction. The resulting bound on the jump functional does not determine wall shear. We therefore select the correction by the response of both the reconstruction and the computed cell averages.

On the prescribed wedge-flow sensitivity table, the best eight and nine functions retain 80.48\% and 92.34\% of the largest common first-order decrease available with all 17 functions. The 90\% criterion therefore selects nine terms. Fitting their coefficients and the energy exponent at finite amplitude gives a single geometric weight S for the four flows.

At fixed OW, the new geometric weight reduces the two-wall shear error by 7.60\% on the \(50\times50\) converging wedge and the inner-wall error by 31.30\% on the \(40\times12\) annulus. The two examples illustrate different mechanisms. In the wedge the reduction is 28.14\% with exact cell averages. Partial cancellation of the reconstruction error by the error induced by the computed averages narrows this advantage. In the annulus, exchanging the computed averages has a larger effect on the shear than changing the reconstruction at either set of averages.

For the coupled turbulent flat-plate calculation, OW+S reduces the skin-friction discrepancy relative to OW+H by 5.96\% against CFL3D and 5.85\% against FUN3D over \(0.2\leq x\leq1.8\). Only the grading rule is active on this rectangular mesh. At \(15^\circ\) incidence the discrepancy in friction reconstructed from a common airfoil velocity field decreases by 1.45\%. OW+S gives the smallest integrated discrepancy among the four combinations in these two tests. Quantifying the effect on a coupled airfoil solution would require advancing the flow with each reconstruction.

\FloatBarrier
\section*{Supplementary material}
The supplementary article derives the two-cell estimates, the error comparison and the support bounds. It documents the fitting procedure, mesh sequences, turbulence-model settings, iteration histories and wall profiles. The accompanying verification package contains the numerical tables, a standalone implementation of the geometric rule and mathematical certificates.

\FloatBarrier
\section*{Author declarations}
\subsection*{Conflict of interest}
The author has no conflicts of interest to disclose.

\subsection*{Author contributions}
\textbf{Chong-Bo Zhou} contributed to conceptualization, methodology, and writing (review and editing).

\subsection*{Funding}
This independent research received no specific funding.

\FloatBarrier
\section*{Data availability}
The supplementary files include paired wall errors, reconstructions at exchanged cell means, grid sequences, wall-friction samples, the geometric-weight code and its coefficients. The verification package also contains the sensitivity data, rational verification scripts and Lean sources for the 90\% threshold. The two external flat-plate solutions are available from the Turbulence Modeling Resource~\cite{tmrplate}. The airfoil tables report panel averages derived from the previously computed solution~\cite{thesis,stretch}. The verification package includes the derived wall data. It omits the original airfoil restart, which comes from a prior study, and the full solver histories.

\appendix

\FloatBarrier
\section{Effect of grid spacing on the transition coefficient}\label{grading}
The transition coefficient depends only on grid geometry. For the wedge of Eq. \eqref{grid}, let \(i,j\) index axial and transverse vertices from zero to \(n\). Write \(t_j=y_{ij}/x_i\) for the slope of the ray through vertex \((x_i,y_{ij})\) and \(h_j=t_{j+1}-t_j\) for the spacing in slope. The area of cell \((i,j)\) is \((x_{i+1}^2-x_i^2)h_j/2\). Its parallel end faces make no contribution to \(D_f\). The two radial edges have a determinant of magnitude \((x_{i+1}-x_i)^2 h_j\). In Eq. \eqref{gate}, summing over the \(n\) axial intervals and the \(n-1\) interior rays yields

\begin{equation}\label{product}
C=\left(\sum_{i=0}^{n-1}\frac{x_{i+1}-x_i}{x_{i+1}+x_i}\right)\left(\sum_{j=1}^{n-1}\frac{|h_j-h_{j-1}|}{h_j+h_{j-1}}\right) .
\end{equation}
For the polygonal annulus the first factor uses successive radial nodes and the second uses the sines of the positive clockwise angular increments with cyclic indexing. For any two positive numbers \(a,b\), set \(s=\tfrac12|\log a-\log b|\). Then \(|a-b|/(a+b)=\tanh s\). Integrating \(1-\mathrm{d}(\tanh s)/\mathrm{d}s=\tanh^2s\leq s^2\) gives \(0\leq s-\tanh s\leq s^3/3\). Hence each factor approaches half the corresponding total variation in logarithmic coordinates if the largest increment tends to zero and the total variation converges.

On the \(50\times50\) grid in Fig. \ref{case_wedge}, we obtain \(C=1.89199\) and \(\eta=1\). On the \(40\times12\) annular grid in Fig. \ref{case_ring}, \(C=0.59098\) and \(\eta=0.34925\). On the rectangular flat-plate grid all opposite edges are parallel, so \(\eta=0\). These values fix the contribution of each factor in Eq. \eqref{deployed} for the three grids.

\FloatBarrier
\section*{Declaration of generative AI and AI-assisted technologies in the manuscript preparation process}
The author used OpenAI Codex (GPT-6) for drafting, translation and revision, reviewed and edited the text, and takes full responsibility for the article.

\FloatBarrier

\end{document}


\hypersetup{pdfauthor={Chong-Bo Zhou}}
\begin{frontmatter}
\title{Supplementary material for “Geometric weighting of variational reconstruction for wall shear on stretched quadrilateral meshes”}
\author{Chong-Bo Zhou\corref{cor1}}
\ead{zcb20@tsinghua.org.cn}
\cortext[cor1]{Corresponding author.}
\address{Independent researcher, Pudong New Area, Shanghai 200120, China}
\begin{abstract}
This supplement derives the quadrilateral capacity estimate and the error comparison along a path of cell means. It documents the selection of geometric terms, calibrates their coefficients and gives the comparison with the reference schemes on the meshes shown in the article. The turbulent-flow checks distinguish coupled iteration from reconstruction of a prescribed field.
\end{abstract}
\end{frontmatter}

\FloatBarrier
\section{Numerical capacity on a two-cell quadrilateral patch}\label{capacity-construction}
Let \(L\) and \(R\) be strictly convex, straight-sided quadrilaterals sharing the entire edge \(f\). Write \(K\in\{L,R\}\) for either cell and \(\Omega_f\) for the interior of their closed union. The input gives the four vertices of each cell in cyclic order and identifies the shared edge. Polygon moments give the cell area \(V_K\) and area centroid \(x_K\). The face length is \(S_f\), the unit normal from \(L\) to \(R\) is \(n_f\), and the centroid distance is \(d_f=|x_R-x_L|\). We use the face-average multipliers \(P_f=S_f/d_f\) for inverse-distance weighting and \(H_f=S_f\sqrt{S_f/d_f}\) for square-root weighting.

Let \(H^1(\Omega_f)\) denote the space of square-integrable functions with square-integrable first weak derivatives. For a scalar field \(v\) in this space, write \(\overline v_K\) for its area average over \(K\). With \(\nabla v\) the gradient and \(\mathrm d A\) the area element, the capacity \(G_f^\star\) is the infimum of \(\int_{\Omega_f}|\nabla v|^2\,\mathrm d A\) subject to \(\overline v_R-\overline v_L=1\). We write \(G_f\) for the numerical estimate obtained below from equilibrated fluxes. The wedge and annulus calculations evaluate \(H_f,G_f\) once per mesh from its geometry. The portable implementation can also take archived values of \(G_f\) indexed by interior face.

\subsection{Mapped equilibrated flux}
Take a piecewise flux \(q\) on the two-cell patch \(\Omega_f\) with a continuous normal component across \(f\), zero normal component on the exterior boundary, and divergence \(-1/V_L\) in \(L\) and \(+1/V_R\) in \(R\)~\cite{fluxrec,equi}. For an exact admissible flux, integration by parts and Cauchy–Schwarz give

\begin{equation}\label{cap-dual-flux}
\overline v_R-\overline v_L=-\int_{\Omega_f}q\cdot\nabla v\,\mathrm{d}A,\qquad G_f^\star\geq\left(\int_{\Omega_f}|q|^2\,\mathrm{d}A\right)^{-1}.
\end{equation}
The bound is sharp when all admissible fluxes are allowed. On the connected two-cell domain, the difference of averages is a bounded linear functional on \(H^1(\Omega_f)\) modulo constants with the gradient norm, by the Poincaré inequality~\cite{brezis}. Use \(\|\cdot\|_{L^2(\Omega_f)}\) for the square-integral norm, abbreviated to \(\|\cdot\|_{L^2}\) on this domain. The Riesz representative \(\varphi\) of the functional satisfies

\begin{equation}\label{cap-dual-attained}
\int_{\Omega_f}\nabla\varphi\cdot\nabla v\,\mathrm d A=\overline v_R-\overline v_L,\qquad G_f^\star=\|\nabla\varphi\|_{L^2(\Omega_f)}^{-2}.
\end{equation}
Indeed, \(-\nabla\varphi\) satisfies the flux conditions in the weak sense, and \(v=\varphi/\|\nabla\varphi\|_{L^2}^2\) has unit difference of averages and attains the bound. This identity motivates minimizing the flux energy in a finite trial space. It does not require the trial space to contain the exact flux.

Let \(F_K\) map the unit square with coordinates \((\xi,\eta)\) onto cell \(K\). On both squares \(\xi=0\) gives the common edge, with \(\eta\) increasing in the same physical direction. Denote the initial point and the vector of the common edge by \(b_f\) and \(e_f\). Let \(w_K\) be the transverse displacement at the first endpoint and \(\Delta_K\) its change between the endpoints. Write \(D F_K\) for the derivative matrix and \(J_K\) for the absolute value of its determinant. The mean of \(J_K\) on the unit square equals \(V_K\). The relative deviation \(z_K=J_K/V_K-1\) is affine with slopes \(\alpha_K\) and \(\gamma_K\) in \(\xi\) and \(\eta\), respectively. Thus

\begin{equation}\label{cap-bilinear-map}
\begin{aligned} F_K(\xi,\eta)&=b_f+\xi w_K+\eta e_f+\xi\eta\Delta_K, & D F_K&=[w_K+\eta\Delta_K,\ e_f+\xi\Delta_K],\\ J_K&=|\det D F_K|=V_K(1+z_K), & z_K&=\alpha_K(\xi-1/2)+\gamma_K(\eta-1/2).\end{aligned}
\end{equation}
We write the reference flux \(\widehat q_K\) as a particular flux plus the rotated gradient of a stream function \(\psi_K\). Let \(i,j\in\{0,1\}\) index the shifted Legendre polynomials \(P_0,P_1\) of degrees zero and one on the unit interval. For \(\psi_K\), the two cells share two coefficients of the functions \((1-\xi)\eta(1-\eta)P_j(\eta)\). Each cell also has four independent coefficients for the bubbles \(\xi(1-\xi)\eta(1-\eta)P_i(\xi)P_j(\eta)\). The ten coefficients determine the correction. Let \(\partial_\xi,\partial_\eta\) denote partial derivatives in the two reference coordinates. Assign the side sign \(\epsilon_K=-1\) in \(L\) and \(+1\) in \(R\). The Piola transformation then yields the physical flux \(q\) in the form

\begin{equation}\label{cap-reference-flux}
\begin{aligned}\widehat q_K&=\begin{pmatrix}\xi-1+\alpha_K(\xi^2-\xi)/2\\ \gamma_K(\eta^2-\eta)/2\end{pmatrix}+\begin{pmatrix}\partial_\eta\psi_K\\-\partial_\xi\psi_K\end{pmatrix},\\ q\circ F_K&=\frac{\epsilon_K}{J_K}D F_K\widehat q_K,\qquad (\epsilon_L,\epsilon_R)=(-1,1).\end{aligned}
\end{equation}
The reference divergence is \(1+z_K\), so the signed Piola map gives \(\epsilon_K/V_K\)~\cite{piola}. The exterior normal trace vanishes since the particular flux has zero exterior normal component and the stream function vanishes there. The common stream-function trace gives the same reference outward trace on both sides of the shared edge. The signs \(\epsilon_K\) convert those traces to matching physical normal fluxes.

Assume that the upper bound \(\rho_K=(|\alpha_K|+|\gamma_K|)/2\) on \(|z_K|\) is less than one. The mapping introduces \(1/J_K\) in the energy integral. For the scalar argument \(z\in[-\rho_K,\rho_K]\), the polynomial \(P_{2,K}\) of degree four majorizes \(1/(1+z)\),

\begin{equation}\label{cap-jacobian-majorant}
P_{2,K}(z)=1-z+z^2-z^3+\frac{z^4}{1-\rho_K},\qquad (1+z)P_{2,K}(z)-1=\frac{z^4(\rho_K+z)}{1-\rho_K}\geq0\quad (|z|\leq\rho_K).
\end{equation}
Each component of \(D F_K\widehat q_K\) has degree at most three in each variable. The product \(|D F_K\widehat q_K|^2P_{2,K}(z_K)/V_K\) has degree at most ten in each variable and is integrated by a tensor product of six-point Gauss rules. A least-squares solve by orthogonal triangular (QR) factorization supplies the ten coefficients. We evaluate the weighted squared residual directly and take its reciprocal as the mapped candidate \(B_{\rm map}\). Severe variation of the Jacobian drives \(\rho_K\) toward one and can make the majorant conservative and the computation sensitive to roundoff. A skinny affine cell still has \(\rho_K=0\). The evaluator checks map regularity and a positive finite squared residual.

\subsection{Strip candidate and rectangular limit}
In the strip test, let \(\tau_f=e_f/S_f\) be the unit tangent and let the endpoint index \(a\in\{0,1\}\) identify the transverse displacements \(w_{K,0}=w_K\) and \(w_{K,1}=w_K+\Delta_K\). The signed heights \(u_{K,a}=w_{K,a}\cdot n_f\) must be negative in \(L\) and positive in \(R\). On each side the ratios \((w_{K,a}\cdot\tau_f)/u_{K,a}\) must agree to a relative tolerance of \(5\times10^{-10}\), with denominator one plus the larger absolute ratio. Their mean defines the shear \(\sigma_K\), and \(a_K=(u_{K,1}-u_{K,0})/(u_{K,1}+u_{K,0})\) defines the taper. The code checks the trapezoid area against \(V_K\) to relative tolerance \(10^{-8}\) and sets shears and tapers of magnitude below \(10^{-11}\) to zero.

Set the strip aspect parameter to \(R_f=S_f^2/(V_L+V_R)\) and the area fraction on side \(L\) to \(m=V_L/(V_L+V_R)\). With the local thickness factors \(f_K=1+a_K(2\eta-1)\), write \(\ell=mf_L\) and \(r=(1-m)f_R\). The transverse coordinate \(y\) ranges over \((-\ell,r)\). The strip maps sidewise to \((\eta+\sigma_K y/R_f,y/R_f)\) in edge-length units. Write \(U\) for the tangential component of the unsheared flux, \(V_K^q\) for its transverse component on side \(K\), and \(F_0\) for the common transverse trace at \(y=0\). Here a prime denotes differentiation with respect to \(\eta\). Section balance gives

\begin{equation}\label{cap-strip-base}
\begin{aligned} U&=\frac{(a_R-a_L)\eta(1-\eta)}{\ell+r}, & F_0&=f_L-(\ell U)^\prime,\\ V_L^{q}&=F_0+y(1/m-U^\prime), & V_R^{q}&=F_0+y(-1/(1-m)-U^\prime).\end{aligned}
\end{equation}
The identity \(((\ell+r)U)^\prime=f_L-f_R\) also gives \(F_0=f_R+(rU)^\prime\). The transverse component at the outer sides takes the values \(-\ell^\prime U\) and \(r^\prime U\), and \(U\) vanishes at both ends. The slopes in \(y\) give the prescribed divergence after scaling. A mismatch in normalized taper forces a tangential flux \(U\). Write \(V^q\) and \(\sigma\) for the piecewise values \(V_K^q\) and \(\sigma_K\). At fixed \(\eta\), let \(M\) be the section average of \(\sigma V^q\) over \([-\ell,r]\), and let \(\mathcal W(\eta,y)\) be the integral of \(\sigma V^q-M\) from \(-\ell\) to \(y\). Let \(p(\eta)\) be a correction with \(p(0)=p(1)=0\) and \(K_p\) its associated transverse flux correction. The dimensionless equilibrated sheared field \(Q_{\rm strip}\) in the sign convention of Eq. \eqref{cap-dual-flux} is

\begin{equation}\label{cap-strip-correction}
\begin{aligned}Q_{\rm strip}&=S_f(q\cdot\tau_f,q\cdot n_f)\\&=-\left(R_fU+\sigma V^q-p(\sigma V^q-M)+\sigma K_p,\ V^q+K_p\right),\\ K_p&=R_f^{-1}\partial_\eta(p\mathcal W).\end{aligned}
\end{equation}
The correction is a rotated gradient with zero exterior trace of the stream function, so it preserves equilibrium. We expand \(p\) in interior linear hat functions on a mesh symmetric about \(\eta=1/2\). The first step is \(\min(1/2,1/(8R_f))\). Steps double toward the midpoint and are then bisected once. The energy matrix is tridiagonal. Thickness integration uses three Gauss points. The tangential rule is checked at 16 and 32 points per interval and, if their relative difference exceeds \(10^{-10}\), at 64 points. The accepted estimate uses 32 points, and the check fails if the 32- and 64-point values differ by more than the tolerance. The strip candidate \(B_{\rm strip}\) is the reciprocal of the smaller evaluated energy of the optimized and uncorrected trials.

The physical area element \(S_f^2\,\mathrm d\eta\,\mathrm dy/R_f\) cancels the factor \(S_f^{-2}\) in \(|q|^2\). For zero taper and equal shears \(\sigma_L=\sigma_R=\sigma\), we have \(U=0\) and \(M=\sigma/2\). The piecewise linear profile \(V^q\) takes the values \(0,1,0\) at \(y=-m,0,1-m\), respectively. Integration over \(y\in[-m,1-m]\) gives

\begin{equation}\label{cap-moments}
\int (V^q)^2\,\mathrm dy=\frac13,\quad\int(V^q-1/2)^2\,\mathrm dy=\frac1{12},\quad\int\mathcal W^2\,\mathrm dy=\frac{\sigma^2}{120}\left[m^3+(1-m)^3\right].
\end{equation}
The terms linear in \(p^\prime\) and \(pp^\prime\) vanish after integration in \(\eta\) because \(p(0)=p(1)=0\). Let \(\lambda=\sqrt{(1+\sigma^2)[m^3+(1-m)^3]/10}/R_f\) denote the coefficient scale for the derivative penalty. Then the energy becomes

\begin{equation}\label{cap-section}
\int_{\Omega_f}|q|^2\,\mathrm dA=\frac1{R_f}\left\{\frac13+\frac{\sigma^2}4+\frac{\sigma^2}{12}\int_0^1\left[(1-p)^2+\lambda^2(p^\prime)^2\right]\,\mathrm d\eta\right\}.
\end{equation}
The integral in braces is minimized by the solution of \(-\lambda^2p^{\prime\prime}+p=1\) with zero endpoint values. It is \(p=1-\cosh((\eta-1/2)/\lambda)/\cosh(1/(2\lambda))\). Multiplication of the differential equation by \(p\) followed by integration by parts reduces the minimum integral to \(\int_0^1(1-p)\,\mathrm d\eta=2\lambda\tanh(1/(2\lambda))\). Taking the reciprocal of the energy gives

\begin{equation}\label{cap-strip-closed}
B_{\rm strip}=\frac{R_f}{1/3+\sigma^2\left[1/4+\lambda\tanh(1/(2\lambda))/6\right]}.
\end{equation}
For zero taper and equal shear within the implementation tolerances the code uses this expression with \(\sigma=(\sigma_L+\sigma_R)/2\). It sets \(G_f=\max(B_{\rm map},B_{\rm strip})\) on eligible faces and \(G_f=B_{\rm map}\) elsewhere. A pair that meets a tolerance need not be an exact strip. A certified bound would have to check the flux on the original cells as well as enclose its energy.

For adjacent rectangles of normal widths \(h_L,h_R\) sharing \(f\), both shear and taper vanish. The strip expression gives \(G_f^\star=3R_f=3S_f/(h_L+h_R)=3S_f/(2d_f)\), and the mapped particular flux attains the same value in exact arithmetic. The reported \(G_f\) uses floating-point geometry, a least-squares solve and strip quadrature. Define \(\overline V\) as the arithmetic mean of all cell areas on the mesh. The length-scaled estimate \(\widetilde G_f=2\sqrt{\overline V}\,G_f/3\) can be compared with \(H_f\). The common rescaling of \(G_f\) preserves the constrained reconstruction minimizer. Hereafter, H, P and G denote the geometric rules with multipliers \(H_f\), \(P_f\) and \(\widetilde G_f\), respectively. A face-average multiplier divided by \(S_f\) gives the multiplier of the physical line integral.

\subsection{Bound on the relative corrections}
Let \(y_f\) be the logarithmic correction on interior face \(f\) and \(r_y=\max_f y_f-\min_f y_f\) its range over the interior faces. For a prescribed bound \(b>0\), restricting the adjusted scores \(\widehat y_f\) to \([0,b]\) limits the ratio of correction factors to \(\exp b\). The smallest possible maximum distortion of the pairwise log differences is

\begin{equation}\label{project-proof}
\min_{0\leq\widehat y_f\leq b}\max_{f,j}\left|(\widehat y_f-\widehat y_j)-(y_f-y_j)\right|=\max\{0,r_y-b\} .
\end{equation}
The two faces with maximum and minimum \(y_f\) give the lower bound. Let \(\Pi_b\) denote the adjustment that first subtracts the minimum of \(y_f\). When \(r_y\leq b\), subtraction alone preserves all differences and attains the bound. When \(r_y>b\), the adjustment additionally scales the differences by \(b/r_y\), which attains the bound in that case. For fixed means, a common positive scaling of the interior weights preserves the minimizer under equality constraints. When the objective also includes boundary penalties, the common factor must generally multiply those terms as well.

\subsection{Grading rule and geometric invariance}
Let \(d_{n,f}=|(x_R-x_L)\cdot n_f|\) be the normal centroid separation. The grading score \(L_f\) depends on the energy ratio \(a_f=\log(\widetilde G_f/H_f)\), the area contrast \(g_f=|V_L-V_R|/(V_L+V_R)\) and the signed length contrast \(z_f=(S_f^2-d_{n,f}^2)/(S_f^2+d_{n,f}^2)\). Define \(p_f\) as the square root of half the sum, over the two adjacent cells and their two pairs of opposite edges, of the squared sines of the angles between opposite edges. The score is

\begin{equation}\label{cap-grade-score}
L_f=z_f^2(1-z_f/3)+(1-z_f^2)(5a_f/8+3g_fz_f)+p_f(64g_f+5z_f).
\end{equation}
Tests on curved boundaries fixed the constants 64 and 5. We then considered \(\alpha_g a_f+2\tau_g g_f z_f\) in place of \(5a_f/8+3g_f z_f\), with \(\alpha_g=i/8\) for integers \(0\leq i\leq8\) and \(\tau_g=j/2\) for integers \(0\leq j\leq4\). We use the derivative weights previously optimized for vortex transport, denoted by OW~\cite{vrprior}. For each development case we divide the primary error by the smaller of the H and G errors, then maximize over the 66 cases. The primary error is a length-weighted root-mean-square skin-friction error for the Blasius flat plate and a length-weighted relative wall-shear error for Hiemenz and annular flow~\cite{bltheory,taylor}. For the lid-driven cavity it is the root-mean-square error of velocity components at the reference stations of Marchi et al.~\cite{marchi}. One \(16\times16\) cavity calculation at Reynolds number 100 supplied a lower bound on each candidate maximum.

For \((\alpha_g,\tau_g)=(5/8,3/2)\), the maximum over all 66 development cases lay below the individual lower bounds of the other candidates. This comparison concerns the discrete parameter grid before introducing the directional factor. In the following formula, \(L\) denotes the array of the face scores \(L_f\). Let \(\Omega\) be the grading direction measure. It is the squared magnitude of the sum of double-angle face-normal directions weighted by \(g_f^2\), divided by \(1+(\sum_f g_f^2)^2\). We then compared and retained the factor involving \(\Omega\) on the same development set. The resulting grading weight is \(R_f^{\,g}=H_f\exp[\Pi_{\log 2}(L)_f+\Omega(1-z_f)(\log 2)/2]\). Annular flows contributed to this preliminary development. The annulus in the article tests the subsequent transfer of the wedge correction to a different flow family.

The base weight \(B_f\) in the article interpolates geometrically between \(R_f^{\,g}\) and the combination of \(H_f,\widetilde G_f\). The final face-average multiplier \(\beta_f\) includes the bounded logarithmic correction to \(B_f\). Under a uniform length rescaling by \(s>0\), the two-dimensional gradient energy is unchanged. Lengths scale by \(s\) and areas by \(s^2\), so \(H_f,\widetilde G_f,R_f^{\,g},B_f,\beta_f\) all scale by \(s\), with their ratios and normalized scores unchanged. A rigid rotation turns the double-angle sum in \(\Omega\) through twice the rotation angle, preserving its norm. The geometric multiplier is thus independent of the axes in exact arithmetic.

This invariance concerns the face multiplier. The jump functional counts each distinct mixed derivative once. Consider a jump of the Hessian of a scalar reconstructed field \(u\), with its \(xx\) component \([u_{xx}]=1\) and its \(xy\) and \(yy\) components zero. The sum of the three squared components is one. A rotation through \(45^\circ\) changes all three magnitudes to \(1/2\), and the squared sum becomes \(3/4\). The complete reconstruction therefore retains a dependence on the Cartesian axes.

\FloatBarrier
\section{Comparison of wall errors at interpolated cell means}\label{path}
We use HW for the spectral derivative weights of Huang et al., PW for the Taylor derivative weights of Pan et al. and OW for the previously optimized vortex-transport derivative weights~\cite{huang,pan,vrprior}. S denotes the geometric rule selected in the article. A label such as OW+S combines the two indicated choices of derivative and geometric weights.

For each scheme, let \(e_0\) be the vector of wall-shear errors reconstructed from the analytical cell means, and let \(e_c\) be its increment when the means from the coupled solve replace the analytical means. The wall error at the computed means is \(h=e_0+e_c\). Along the affine interpolation of the two sets of means, the constrained linear reconstruction gives the error \(e(t)=(1-t)e_0+th\) at fraction \(t\in[0,1]\). Thus \(t=0\) denotes the analytical means and \(t=1\) the computed means of the scheme. Let \(\tau_q^\star\) and \(\omega_q>0\) be the reference shear and wall quadrature weight at point \(q\), with \(\sum_q\omega_q(\tau_q^\star)^2>0\). The normalized inner product and norm for shear arrays \(u,v\) are

\begin{equation}\label{supp-wallnorm}
\langle u,v\rangle_\omega=\frac{\sum_q\omega_q u_qv_q}{\sum_q\omega_q(\tau_q^\star)^2},\qquad \|u\|_\omega^2=\langle u,u\rangle_\omega .
\end{equation}
Write \(Q_0\) for the norm squared at the analytical means, \(Q_\times\) for the mixed term before multiplying by \(t\), and \(Q_c\) for the squared norm of the increment. The wall error satisfies

\begin{equation}\label{interaction}
\|e(t)\|_\omega^2=\underbrace{\|e_0\|_\omega^2}_{Q_0}+t\,\underbrace{2\langle e_0,e_c\rangle_\omega}_{Q_\times}+t^2\underbrace{\|e_c\|_\omega^2}_{Q_c}.
\end{equation}
For a scheme \(b\), write \(E_b(t)\) for the wall error norm and \(e_{c,b}\) for the error increment due to the change in cell means. When the derivative weights are fixed at OW, a geometric rule in the subscript identifies the scheme. In the following test let \(B\) label a reference scheme, \(S\) a trial scheme and \(r\geq0\) a prescribed error factor. Let \(j=0,1\) index the two endpoints. Write \(\Delta_j\) for the difference of the scaled squared errors, with \(\Delta_0\) evaluated at the analytical means and \(\Delta_1\) at the computed means. Let \(\Delta_c\) denote the corresponding difference for the error increments. Thus

\begin{equation}\label{deltas}
\begin{aligned}\Delta_j&=r^2 E_B(j)^2-E_S(j)^2,\quad j=0,1,\\\Delta_c&=r^2\|e_{c,B}\|_\omega^2-\|e_{c,S}\|_\omega^2 .\end{aligned}
\end{equation}
\mystatement{Theorem 1}The bound \(E_S(t)\leq r E_B(t)\) holds at every interpolated mean if and only if

\begin{equation}\label{test}
\boxed{\ \Delta_0\geq0,\quad \Delta_1\geq0,\quad \Delta_c\leq\left(\sqrt{\Delta_0}+\sqrt{\Delta_1}\right)^2\ } .
\end{equation}
\mystatement{Proof}The endpoints give the first two inequalities. Set \(u=\sqrt{\Delta_0}\), \(v=\sqrt{\Delta_1}\). Eliminating the mixed inner product from Eq. \eqref{interaction} gives

\begin{equation}\label{gap}
\begin{aligned}r^2 E_B(t)^2-E_S(t)^2&=(1-t)\Delta_0+t\Delta_1-t(1-t)\Delta_c\\&=[(1-t)u-tv]^2+t(1-t)[(u+v)^2-\Delta_c].\end{aligned}
\end{equation}
The bound on \(\Delta_c\) suffices. For \(uv>0\) it is necessary by evaluating at \(t=u/(u+v)\). If \(u=0\), divide the first expression by \(t\) and let \(t\) decrease to zero. This gives \(\Delta_c\leq v^2\). If \(v=0\), division by \(1-t\) gives the other limit. These arguments include the case of two zero endpoint differences.

For \(r=1\), a decrease in the increment norm can therefore coexist with a larger interior error. In particular, the last inequality in Eq. \eqref{test} bounds the admissible curvature in terms of the gains at the two endpoints. It can be evaluated with just three wall inner products for each geometry.

For the \(50\times50\) wedge, let \(D_b(t)=E_b(t)^2-E_{\mathrm{OW+S}}(t)^2\), with each scheme interpolating from the same analytical averages to its own computed averages. We evaluate each quadratic at both endpoints and, if convex with an interior minimum, at its vertex. Using the unrounded wall inner products, the minima for HW+H, PW+P and OW+H are approximately \(6.3552\), \(0.5934\) and \(0.1494\) in units of \(10^{-12}\). Thus OW+S has the lowest two-wall error throughout this interpolation. For OW+H the minimum gap occurs at \(t=1\).

For the inner wall of the annulus, all three coefficients of \(E_{\mathrm{OW+H}}(t)^2-E_{\mathrm{OW+S}}(t)^2\) in the basis \(1,t,t^2\) are positive. Positivity over the interval follows directly. Both checks concern the recorded discrete errors.

We use H and the capacity estimate G as two starting states for sensitivity analysis and calibration. At each \(t\), let \(R_b(t)\) be the error for scheme \(b\) divided by the smaller reference error, and let \(R_b^{\max}\) be its maximum over the interpolation interval. Thus

\begin{equation}\label{ratio}
R_b(t)=\frac{E_b(t)}{\min\{E_H(t),E_G(t)\}},\qquad R_b^{\max}=\max_{0\leq t\leq 1}R_b(t).
\end{equation}
Both reference norms are positive throughout the design paths. Applying Eq. \eqref{test} once per reference gives a finite test for \(R_b^{\max}\leq r\). In the flow comparisons, by contrast, we isolate the geometric effect by keeping the derivative penalties fixed and replacing the conventional geometry H alone.

\FloatBarrier
\section{Sensitivity data and choice of terms}\label{sens}
\subsection{Design flows and normalization}
The design flows follow the same Jeffery–Hamel solution and grid construction as the wedge calculations in the article, with uniform axial spacing~\cite{jeff,hamel,pet}. The symbols \(\alpha,Re,n,R\) denote half-angle, Reynolds number, number of cells in each direction and target aspect ratio at the narrow end. The converging wedge illustrated in the article has a distinct parameter combination.

\begin{table}[!htbp]
\caption{Design family. Each row denotes a Cartesian product of the wedge half-angle \(\alpha\), Reynolds number \(Re\), number of cells per direction \(n\), and target aspect ratio \(R\) at the narrow end, including both signs of the radial velocity.}\label{discovery}
\centering\setlength{\tabcolsep}{4pt}
\small
\begin{tabular}{@{}lrrr@{}}
\toprule
\(\alpha\) (deg) & \(Re\) & \(n\) & \(R\) \\
\midrule
5, 10, 20 & 10, 25 & 20, 32 & 64, 256 \\
7, 13, 18 & 15, 22 & 24, 36 & 96, 192 \\
15 & 20 & 16, 24, 32, 48 & 32, 128, 320 \\
\bottomrule
\end{tabular}
\end{table}
The functions \(a,z,g,p\) below are the face quantities \(a_f,z_f,g_f,p_f\) defined in the grading construction, with the face index suppressed. The opening \(D_f\) isolates the pair of opposite edges associated with face \(f\). If \(l_{K,f}\) and \(l_{K,f}^{\rm opp}\) are the vectors along these two edges of cell \(K\), then \(D_f\) averages \(|\det(l_{K,f},l_{K,f}^{\rm opp})|/(2V_K)\) over \(L,R\). The scalar \(v_f=\tfrac12\log[(V_L+V_R)/(2\overline V)]\) locates the pair by area relative to the mesh mean. Its interior-face mean is \(\overline v\).

Let \(w_f\) be half the number of adjacent cells with at least one edge unpaired on the reconstruction mesh. The indicators \(w_{1f}\) and \(w_{2f}\) equal one when \(w_f=1/2\) and \(w_f=1\), respectively, and are zero otherwise. We likewise write \(D,v,w,w_1,w_2\) for the corresponding face quantities with the subscript \(f\) omitted. This gives the candidate set \(\mathcal D\) in the following order, with products formed before normalization.

\begin{equation}\label{dictionary}
\mathcal D=\{a,z,z^2,az,g,gz,p,pz,D,v,(v-\overline v)z,w,wz,w_1,w_1z,w_2,w_2z\}.
\end{equation}
Index the candidates by \(j=1,\ldots,17\). Let \(F_j(f)\) be the value of candidate \(j\) on face \(f\), and let \(l_j,u_j\) be its minimum and maximum over the interior faces of that mesh. Let \(\phi_{fj}\) be the normalized value of \(F_j(f)\) and \(\theta_j\) its coefficient. The vector \(\theta\) of these coefficients determines the logarithmic score \(y_f(\theta)\) through

\begin{equation}\label{feature}
\phi_{fj}=\frac{F_j(f)-(u_j+l_j)/2}{\max\{(u_j-l_j)/2,2^{-14}\}},\qquad y_f(\theta)=\sum_{j=1}^{17}\theta_j\phi_{fj}.
\end{equation}
The three rows of Table \ref{discovery} give 60 combinations before the flow direction is specified. The same grid is used at different Reynolds numbers, leaving 36 distinct geometries. The smallest half-range over all functions and grid records is \(0.0051546391\ldots\), above \(2^{-14}\), so the lower limit in Eq. \eqref{feature} is inactive. The design calculation used the logarithm of the local length before division by \(\sqrt{\overline V}\). This adds a mesh constant to \(v\) which cancels in both centering operations. Reconstructing all 17 normalized columns by both formulas gives a maximum absolute difference below \(2\times10^{-15}\) on the archived grids.

\subsection{Dependence among the geometric functions}
The energy ratio \(a_f\) and the local scale \(v_f\) satisfy

\begin{equation}\label{shapearea}
\exp(a_f+v_f)=\frac{2G_f}{3P_f}\sqrt{\frac{V_L+V_R}{2S_fd_f}} .
\end{equation}
This follows by substituting \(H_f=P_f\sqrt{S_fd_f}\). For the exact energy of two rectangles, \(G_f=3P_f/2\) and \(V_L+V_R=2S_fd_f\). Both factors on the right are then unity. For a general pair, both the energy and the relation between centroid distance and area can change. Thus the two columns need not coincide up to sign.

For the boundary columns the dependence is exact on any mesh. Write \(m_j=(u_j+l_j)/2\) and \(h_j=\max\{(u_j-l_j)/2,2^{-14}\}\). For any three raw columns \(F_j=F_k/2+F_l\), substitution into Eq. \eqref{feature} yields

\begin{equation}\label{boundaryaffine}
h_j\phi_{fj}=\tfrac12 h_k\phi_{fk}+h_l\phi_{fl}+\tfrac12 m_k+m_l-m_j .
\end{equation}
Let \(\Delta\phi_j=\phi_{fj}-\phi_{f^\prime j}\) for any two faces \(f,f^\prime\) of the same mesh. The constant in Eq. \eqref{boundaryaffine} drops out. For the boundary functions we have \(w=w_1/2+w_2\) and \(wz=w_1z/2+w_2z\), which give

\begin{equation}\label{boundarydiff}
\begin{aligned}\Delta\phi_w&=\frac{h_{w_1}}{2h_w}\Delta\phi_{w_1}+\frac{h_{w_2}}{h_w}\Delta\phi_{w_2},\\ \Delta\phi_{wz}&=\frac{h_{w_1z}}{2h_{wz}}\Delta\phi_{w_1z}+\frac{h_{w_2z}}{h_{wz}}\Delta\phi_{w_2z} .\end{aligned}
\end{equation}
On the design grids, \(w\) takes all three values, so \(h_w=h_{w_1}=h_{w_2}=1/2\). On each face the normalized columns satisfy \(\phi_{fw}=\phi_{f,w_1}/2+\phi_{f,w_2}+1/2\). The constant is immaterial after applying the range limit. For the products, \(h_{w_1z}/(2h_{wz})\) ranges from 0.498022 to 0.499994, to six decimal places. A representation valid on one mesh can thus require different coefficients on another. These identities hold for the geometric columns before numerical differentiation and rounding.

Changing the scale of a column without transforming the coefficient constraint changes the set of admissible face perturbations. Thus a minimum number of terms is meaningful only with a specified set of functions, normalization and coefficient constraint.

\subsection{Three moments and their discrete derivatives}
Index each pair of a flow condition and a starting weight, H or G, by \(i\). There are 240 such pairs. Let \(\beta_{if}\) denote the starting multiplier on interior face \(f\) of pair \(i\). At coefficient array \(\theta\), shared by all pairs, the perturbed multiplier is \(\beta_{if}(\theta)=\beta_{if}\exp[y_f(\theta)]\). We use \(s=1-t\) to measure the fraction of the mean error removed, starting from the coupled solution at \(s=0\). Let \(h_i(\theta)\) and \(e_{0i}(\theta)\) be the wall errors at computed and analytical cell means, respectively, under the perturbed weight. At fixed \(\theta\) the interpolated error is \((1-s)h_i(\theta)+s e_{0i}(\theta)\). Denote the squared norm at the computed means, the cross inner product and the squared norm at the analytical means by \(M_{i0},M_{i1},M_{i2}\), respectively. These three moments satisfy

\begin{equation}\label{moments}
\begin{aligned}M_{i0}(\theta)&=\|h_i(\theta)\|_\omega^2,\qquad M_{i2}(\theta)=\|e_{0i}(\theta)\|_\omega^2,\\ M_{i1}(\theta)&=\langle h_i(\theta),e_{0i}(\theta)\rangle_\omega .\end{aligned}
\end{equation}
For three controls \(a,b,c\), let \(\mathcal B_s(a,b,c)=(1-s)^2a+2s(1-s)b+s^2c\). This quadratic Bernstein form acts componentwise on derivatives~\cite{bernstein}. Then \(M_i(s,\theta)=\mathcal B_s(M_{i0}(\theta),M_{i1}(\theta),M_{i2}(\theta))\) is the squared error norm. With the positive scale \(m_i^0=M_i(0,0)\) fixed at the unperturbed coupled solution, write \(\partial_\theta\) for the row of partial derivatives with respect to the coefficients. Define the denominator \(b_i\) and the scaled derivative row \(A_i\) by

\begin{equation}\label{slope}
b_i(s)=\frac{M_i(s,0)}{m_i^0},\qquad A_i(s)=-\frac{\partial_\theta M_i(s,0)}{2m_i^0}.
\end{equation}
Let \(d\) be a direction in coefficient space and \(\varepsilon\) the signed step along it. For \(b_i(s)>0\), the relative rate of error decrease at zero step is

\begin{equation}\label{benefit}
-\left.\frac{\mathrm{d}}{\mathrm{d}\varepsilon}\log\sqrt{M_i(s,\varepsilon d)}\right|_{\varepsilon=0}=\frac{A_i(s)d}{b_i(s)} .
\end{equation}
The middle moment is essential. Its derivative contains the response of the fixed-mean reconstruction tested against the solved error and the response of the coupled solution tested against the fixed-mean error. Dropping either term would change the optimization even if both endpoint derivatives were exact.

Let \(X\) contain the primal unknowns and constraint multipliers, and let \(F\) denote the residual of either discrete system including its constraints. The state equation is \(F(X,\theta)=0\). For a scalar functional \(L(X,\theta)\), let \(\lambda\) be the discrete adjoint vector. Subscripts \(X\) and \(\theta_j\) denote partial derivatives with respect to the state and the indicated coefficient. A superscript \(\mathsf T\) denotes transpose. The adjoint equations are~\cite{adj,adjvis}

\begin{equation}\label{adjoint}
F_X^{\mathsf T}\lambda=L_X^{\mathsf T},\qquad \frac{\mathrm{d}L}{\mathrm{d}\theta_j}=L_{\theta_j}-\lambda^{\mathsf T}F_{\theta_j}.
\end{equation}
The reconstruction and steady Jacobians are factored separately. Each factorization serves two right-hand sides, obtained by pulling back \(e_0\) and \(h\) through the wall trace. Thus four adjoint solves give the derivatives of all three moments, regardless of the number of faces or candidate columns. This argument requires differentiable solution branches and nonsingular reduced Jacobians. A separate tangent calculation provides a numerical check.

For the parameters in Table \ref{discovery}, differentiation at both H and G supplies the design data. Each path supplies three controls for the denominator and three controls for each of the 17 numerator columns in Eq. \eqref{slope}. The numerical values are rounded to multiples of \(10^{-12}\) before certification. We refer to this rational input as the design table. All support statements below specify the table and normalization to which they apply.

\subsection{Minimum support for common descent}
The support \(\operatorname{supp}d\) consists of the column indices with nonzero coefficients, and \(\|d\|_1=\sum_j|d_j|\). Let \(k\) bound the number of nonzero coefficients, and let \(\sigma\in[0,1]\) be the largest fraction of the mean error removed from the solved state. The optimal common margin \(\Gamma_k(\sigma)\) is the largest attainable lower bound on the rate over all design rows \(i\) and positions \(s\in[0,\sigma]\),

\begin{equation}\label{primal}
\Gamma_k(\sigma)=\max_{\substack{\|d\|_1\leq1\\|\operatorname{supp}d|\leq k}}\ \min_{\substack{i\\0\leq s\leq\sigma}}\frac{A_i(s)d}{b_i(s)} .
\end{equation}
The zero direction is admissible. The minimum support size for strict common descent is \(k_\star(\sigma)=\min\{k:\Gamma_k(\sigma)>0\}\), with value \(+\infty\) if this set is empty. The endpoint criterion is \(\sigma=0\), while \(\sigma=1\) tests all interpolated means. We use the shorthand \(\Gamma_k=\Gamma_k(1)\).

\mystatement{Theorem 2}Assume a finite design family and \(b_i(s)>0\) on \([0,\sigma]\). Fix a nonempty column set \(J\), and let \(A_{i,J}\) and \(d_J\) denote the restrictions of the row and direction to these columns. Write \(C_J\) for the convex hull of the normalized rows \(A_{i,J}(s)/b_i(s)\) over all \(i\) and \(s\in[0,\sigma]\). For a row \(v\in C_J\), denote the largest absolute component by \(\|v\|_\infty\), and let \(|J|\) be the number of columns in \(J\). The best margin on \(J\) is \(\min_{v\in C_J}\|v\|_\infty\). Strict descent on \(J\) is impossible exactly when a convex combination of at most \(|J|+1\) normalized restricted rows is zero.

\mystatement{Proof}The normalized rows are a compact set by continuity and strict positivity. Their convex hull in the finite-dimensional column space is compact. Minimizing a linear functional on the rows or on their convex hull gives the same value. Applying the bilinear minimax theorem~\cite{sion} to the convex hull and the unit \(\ell^1\) ball gives

\begin{equation}\label{dual}
\max_{\|d_J\|_1\leq1}\min_{v\in C_J}v d_J=\min_{v\in C_J}\max_{\|d_J\|_1\leq1}v d_J=\min_{v\in C_J}\|v\|_\infty .
\end{equation}
The last equality follows by selecting the signed coordinate of largest magnitude. A zero minimum is equivalent to membership of the origin in the convex hull. The support bound on the combination follows from Carathéodory’s theorem~\cite{convana}. Taking the largest restricted margin over all admissible \(J\) proves attainment in Eq. \eqref{primal}.

Index a finite list by \(l\). Each entry consists of a design-row index \(i_l\), a position \(s_l\in[0,\sigma]\) and a positive multiplier \(\lambda_l\). Let \(A_{i_l,j}\) denote component \(j\) of row \(A_{i_l}\). A trial \(U\geq0\) bounds the margin from above on any column set \(J\) whose entries satisfy

\begin{equation}\label{upper}
\left|\sum_l\lambda_l A_{i_l,j}(s_l)\right|\leq U\sum_l\lambda_l b_{i_l}(s_l),\qquad j\in J.
\end{equation}
To verify the bound, multiply the common descent inequalities by the positive multipliers, sum, and apply the unit \(\ell^1\) constraint. This argument allows either sign of \(d_j\). The resulting face weights remain positive because the score enters an exponential.

\subsection{A continuous test with no sampling gap}
For a fixed direction \(d\), a candidate lower bound \(L\) is valid if \(A_i(s)d-Lb_i(s)\geq0\) for every row on \([0,\sigma]\). If \(\sigma=0\), evaluate at the endpoint. If \(\sigma>0\), the substitution \(s=\sigma u\) gives a quadratic \(\mathcal B_u(a,b,c)\) in the Bernstein form with coefficients \(a,b,c\) on \(u\in[0,1]\). The necessary and sufficient test is~\cite{copos}

\begin{equation}\label{cone}
a\geq0,\qquad c\geq0,\qquad \left(b\geq0\ \ \text{or}\ \ b^2\leq ac\right).
\end{equation}
The endpoints give the first two requirements. If \(b<0\), set \(x=u/(1-u)\). The sign in the interior equals the sign of \(a+2bx+cx^2\) for \(x>0\). When \(c>0\), the minimum is \(a-b^2/c\). When \(c=0\), the negative linear term prevents nonnegativity. For a proposed upper bound \(r\geq0\) on the ratio in Eq. \eqref{ratio}, apply the same test to \(r^2 E_{\rm ref}(t)^2-E_b(t)^2\), with \({\rm ref}\in\{\mathrm H,\mathrm G\}\).

For the unrounded derivatives, suppose that \(A_i(s)d\geq\gamma b_i(s)\) with a common rate \(\gamma>0\) throughout the tested interval. Assume that the solution branches are twice continuously differentiable, with the second derivative of the log norm along \(d\) bounded above by \(M>0\) for the same neighborhood of \(\varepsilon=0\) for all \(i,s\). For nonnegative steps \(\varepsilon\) in this neighborhood, Taylor’s theorem gives

\begin{equation}\label{local}
\log\frac{\sqrt{M_i(s,\varepsilon d)}}{\sqrt{M_i(s,0)}}\leq-\gamma\varepsilon+\frac12 M\varepsilon^2 .
\end{equation}
A positive step below \(2\gamma/M\) in the common neighborhood guarantees a decrease. Under the stated regularity, compactness gives a uniform bound, while its numerical value depends on the flow problems. We test the finite step with full steady solves and calibrate the final coefficients separately.

\FloatBarrier
\section{Minimum number of terms and sharp bounds}\label{supportcert}
\subsection{Minimum support as a function of the tested interval}
For a fixed set of columns, we solve linear programs on a finite set of positions and add any violating stationary points~\cite{sip,shapiro}. Branching by column deletion provides candidate supports. The numerical search proposes bounds. We accept a lower bound only after an exact rational test of Eq. \eqref{cone} on every row. To accept an upper bound, the column sets covered by the positive mixtures in Eq. \eqref{upper} must contain every support of the stated size. This second step is independent of the numerical convergence of the search.

\mystatement{Theorem 3}For the design table with Eq. \eqref{feature}, the minimum number of terms on the full interval is six. Exactly two six-term supports admit strict common descent. They share \(z,gz,pz,D,wz\). The remaining term is either \(az\) or \((v-\overline v)z\).

\mystatement{Proof}For any five columns there is a positive mixture for which the restricted numerator row is exactly zero. A family of 1746 rational mixtures covers the 6188 five-column sets. Since any smaller set can be enlarged to five columns, Eq. \eqref{upper} with \(U=0\) excludes all smaller sets as well. For the two stated supports, rational directions give lower bounds of \(3.40\times10^{-4}\) and \(1.83\times10^{-4}\) by Eq. \eqref{cone}. A second cover excludes the remaining 12,374 six-column sets. The supplementary material gives the witnesses, coverage test and perturbation bounds.

\begin{figure}[!htbp]
\centering
\includegraphics[width=1.0\linewidth]{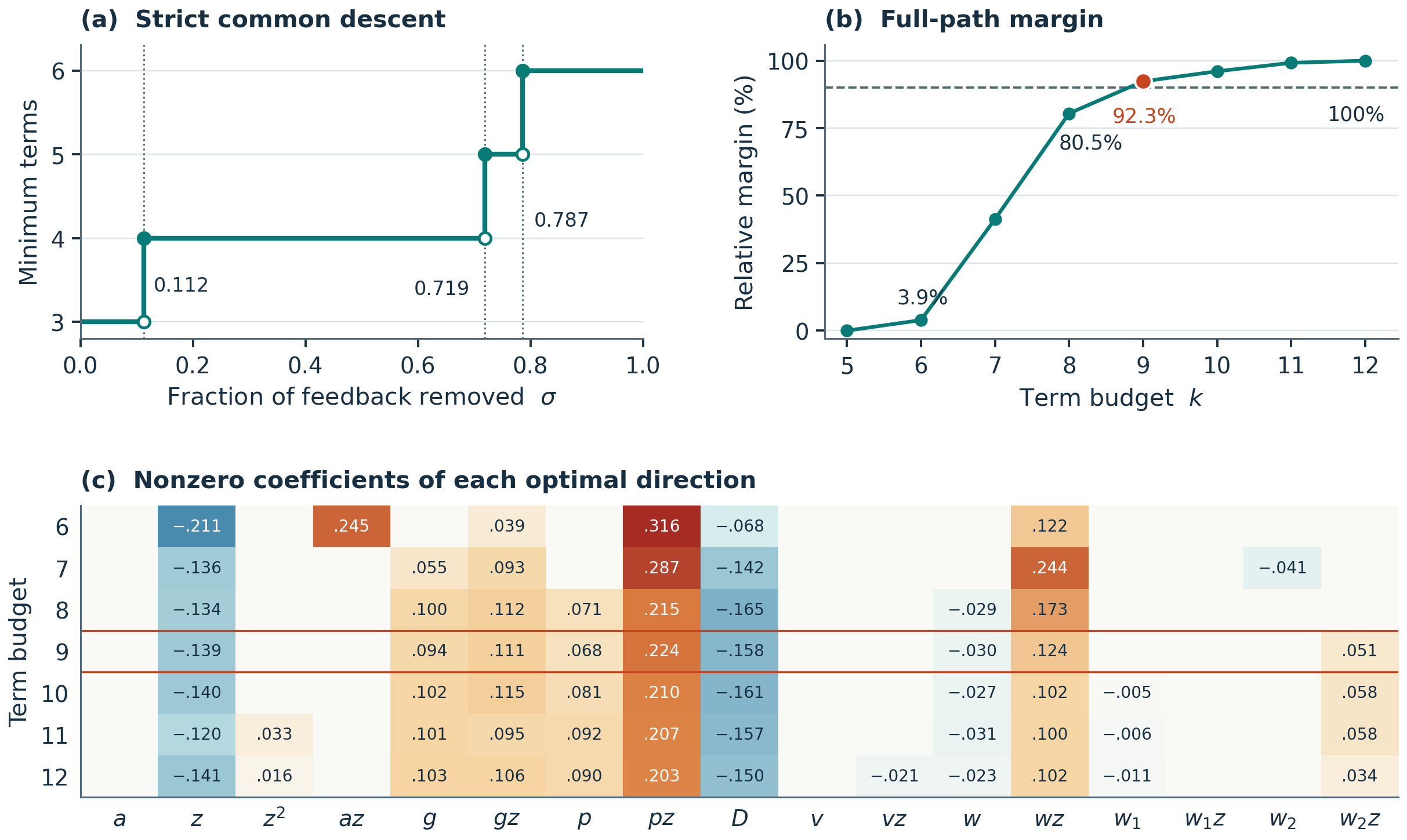}
\caption{Geometric support on the design table. (a) Minimum term count \(k_\star(\sigma)\) for strict descent as a function of the removed fraction \(\sigma\) of the mean error. Filled circles give the value at each transition. Open circles give the left limit. (b) Relative margin \(100\Gamma_k/\Gamma_{17}\) in percent for term budget \(k\). (c) Coefficients of the optimum directions. Blank entries are zero, and \(vz\) denotes \((v-\overline v)z\). The highlighted row is selected.}\label{sparsity}
\end{figure}

The endpoint alone requires only three terms. Adding more of the path cannot decrease \(k_\star\), since every previously tested position remains in the enlarged interval. For \(k=3,4,5\) define \(\rho_k=\sup\{\sigma:\Gamma_k(\sigma)>0\}\). The three transitions can be located without discretizing \(\sigma\). Table \ref{radius} and Fig. \ref{sparsity}(a) show the result.

\begin{table}[!htbp]
\caption{Upper endpoint \(\rho_k\) of the strictly feasible interval for budget \(k\), the allowed number of terms. At the endpoint the margin is zero. The limiting support maximizes the interval.}\label{radius}
\centering\setlength{\tabcolsep}{4pt}
\small
\begin{tabular}{@{}rrlr@{}}
\toprule
\(k\) & \(\rho_k\) & Limiting support & Interior contacts \\
\midrule
3 & 0.1124542231 & \(z,pz,w_2z\) & 0 \\
4 & 0.7185551850 & \(z^2,pz,D,w_2z\) & 2 \\
5 & 0.7865372957 & \(z^2,pz,D,wz,w_2\) & 2 \\
\bottomrule
\end{tabular}
\end{table}
At each transition a nonzero limiting direction satisfies all numerator inequalities weakly. A positive mixture of its contact rows annihilates the supported columns, excluding strict positivity at the boundary. Before the boundary, the remaining zero contacts can all be lifted by adding an arbitrarily small multiple of a direction that is strictly feasible just below the transition. Compactness protects the constraints away from these contacts. All other supports of the same size are excluded below the boundary. Sec. \ref{sharp} gives the interval argument.

\subsection{From feasibility to a useful margin}
The best six-term direction retains only 3.88\% of the unrestricted margin \(\Gamma_{17}\). We therefore set a target of at least 90\% of that margin and determine the fewest terms required to meet it.

\mystatement{Theorem 4}For the design table, \(\Gamma_8<0.9\Gamma_{17}<\Gamma_9\). The unique maximizing nine-term support \(J_9\) is

\begin{equation}\label{support}
J_9=\{z,g,gz,p,pz,D,w,wz,w_2z\}.
\end{equation}
\mystatement{Proof}The positive-mixture bounds give \(\Gamma_8\leq0.00706\) and \(\Gamma_{17}\leq0.00877\). A nine-term direction gives \(\Gamma_9\geq0.00809430782931\). Since \(\Gamma_{17}\geq\Gamma_9\), the strict inequalities follow. The finite certificates for these three bounds have been checked by the Lean 4 kernel~\cite{lean}. A separate rational exclusion lowers the upper bound for every other nine-term set to less than 0.008077. The tighter active-set calculation of Sec. \ref{sharp} yields \(\Gamma_9=0.0080943080\) and \(\Gamma_{17}=0.0087657685\) to the digits shown.

Only two of the 24,310 nine-term sets reach the 90\% target. Replacing \(w_2z\) by \(w_1z\) gives the second set. Both include the same eight-term core. Neither contains a feasible six-term set. A procedure that retained every term in a minimal feasible support and added columns one at a time would therefore miss both solutions. The unrestricted optimizer is unique and has exactly twelve nonzero entries.

\begin{figure}[!htbp]
\centering
\includegraphics[width=1.0\linewidth]{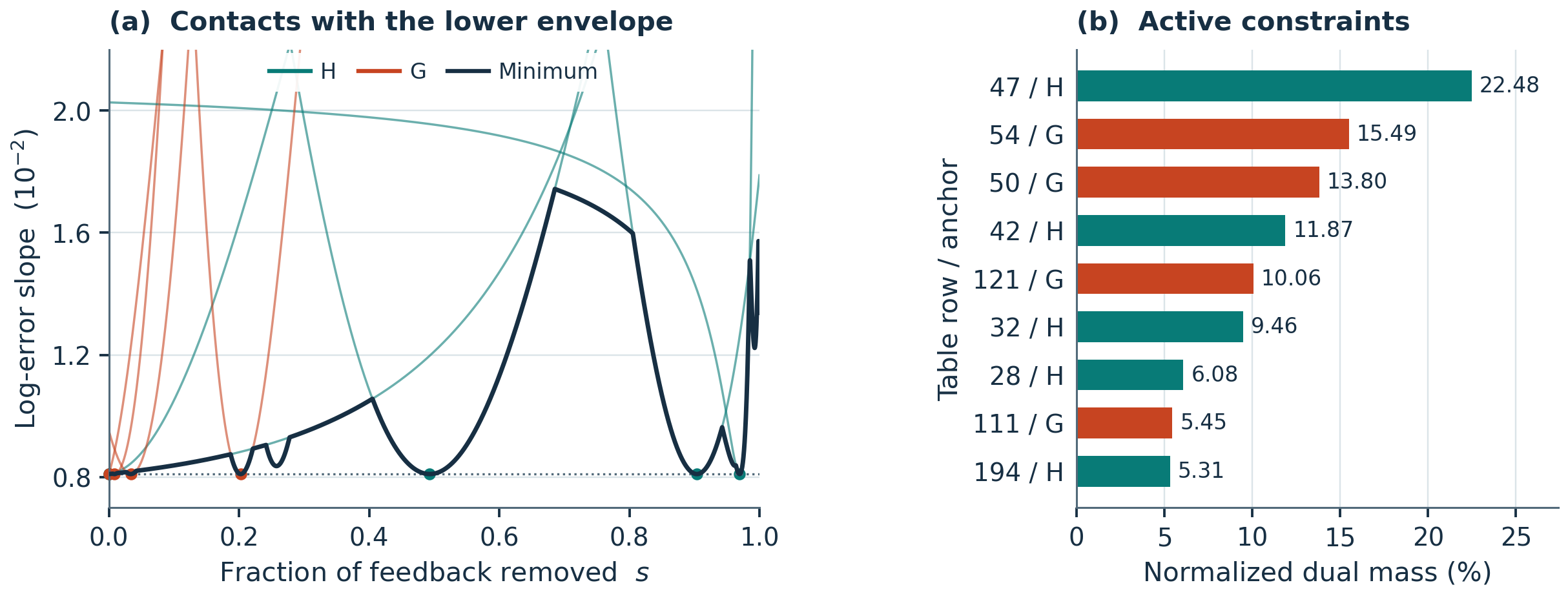}
\caption{Constraints determining the optimal nine-term direction. (a) The thick curve is the minimum of \(A_i(s)d/b_i(s)\) over all 240 design rows, with \(s=1-t\) the fraction of the mean error removed. Thin curves show the nine rows attaining the optimal rate at a marked position. Six contacts occur in the interior and three at \(s=0\). (b) The dual weights, after weighting by the denominators at the contacts and normalizing to sum to one. H and G identify the starting geometries. Row indices are one-based.}\label{saddle}
\end{figure}
Figure \ref{saddle} illustrates the limitation of sampling a few mean states. Six of the nine active rows touch the optimum away from the endpoints. Both references and both flow directions carry positive dual mass. No single flow supplies the limiting constraint over the whole path.

\subsection{Necessary geometric terms under the retention criterion}
A term in an optimal nine-term rule need not be necessary in a longer rule. To identify terms needed at any support size, fix an allowed set \(J\) and denote its best margin by \(\gamma(J)\). A set qualifies if \(\gamma(J)\geq0.9\Gamma_{17}\). For each term \(j\) we remove that term alone and optimize again over every remaining coefficient.

\mystatement{Theorem 5}For the given design table, the terms present in every qualifying allowed set are exactly \(z,g,gz,p,pz,D\). Moreover, at least one of \(wz,w_1z,w_2z\) is necessary even for strict common descent.

\mystatement{Proof}If \(J\subset K\), extending a direction by zero gives \(\gamma(J)\leq\gamma(K)\). A term is indispensable exactly when the set of all other columns fails. For the six stated deletions, the upper bounds from Eq. \eqref{upper} are all below \(0.712\Gamma_{17}\). For each of the other eleven deletions, a feasible direction reaches more than \(0.95\Gamma_{17}\). Removing all three boundary products admits a positive mixture whose restriction to the remaining 14 columns vanishes. The corresponding lower and upper witnesses are supplied as rational numbers.

\begin{figure}[!htbp]
\centering
\includegraphics[width=1.0\linewidth]{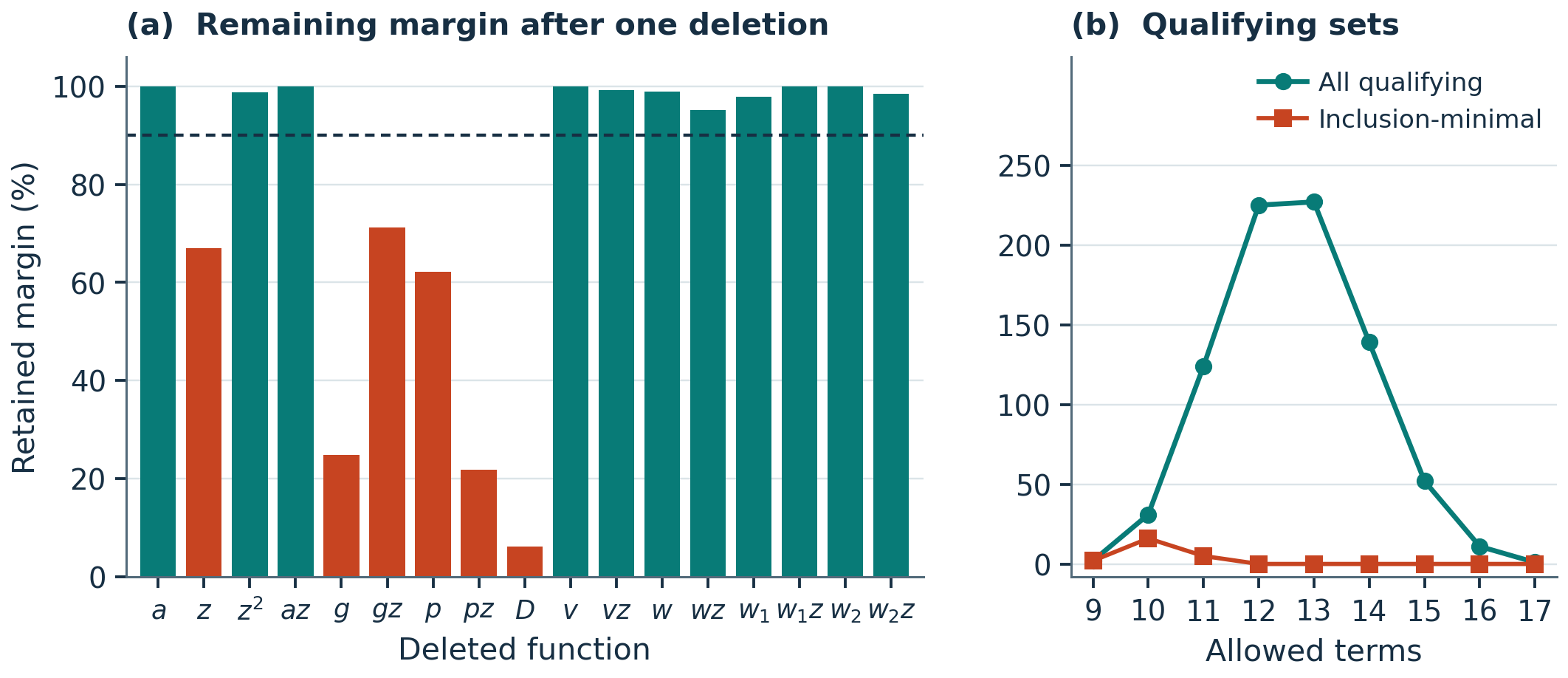}
\caption{Best fraction of the full margin retained after deleting one function and optimizing the other sixteen. The dashed line marks the 90\% target. The right panel counts allowed sets reaching the target and those that remain minimal under inclusion. Here \(vz=(v-\overline v)z\).}\label{omit}
\end{figure}
The distinction between \(p\) and \(D\) is consequential on a wedge. Every cell contributes the same opening magnitude to \(p\) for each of its faces. By construction \(D\) vanishes for the parallel cross-sections and is nonzero for the radial faces. The latter information cannot be recovered with high margin from the other sixteen columns. Omitting \(D\) leaves 6.14\% of the margin. The corresponding fractions without \(p z\) and \(g\) are 21.89\% and 24.80\%. These percentages characterize a directional derivative, not a change in the wall stress itself.

Six necessary terms do not by themselves guarantee feasibility. Among all 131,072 allowed sets, 812 reach the target. Of these, 23 have no proper qualifying subset. Their sizes are nine (two sets), ten (sixteen sets) and eleven (five sets). Consequently, adding terms successively to a single small set can produce a longer rule than necessary.

\subsection{Dependence of the support bounds on the dictionary}
The primitive geometric quantities are \(a,z,g,p,D,v,w\). A selected subset of these quantities supplies all prescribed functions in \(\mathcal D\) that depend only on that subset. Four primitive quantities suffice for strict descent. The only feasible four-quantity choice is \(z,p,D,w\), and at least seven of its expansion terms are needed. Its best margin is 10.89\% of the unrestricted value. Adding \(g\) raises this figure to 99.21\% when the term count is unrestricted. The two feasible six-term supports each use six primitive quantities. Thus minimizing the number of primitive quantities and minimizing the number of fitted terms give different choices.

The scaling in Eq. \eqref{feature} is consequential. Replacing the mesh-dependent divisors by fixed common divisors from the design family changes the minimum from six to five, and the 90\% threshold from nine to eight. A positive mixture of 18 rows from the two tables annihilates all 17 columns. By Eq. \eqref{upper}, even with unlimited support within this dictionary no single coefficient direction gives strict descent under both conventions. The two parameterizations would be equivalent on a single mesh by diagonal rescaling. A single diagonal change of coordinates cannot generally perform the required rescaling on every mesh.

These counts concern the perturbation of the reference weights, not the cost of forming the reference itself. They hold for the indicated finite set of geometries and states. Extension of the selected support to other meshes requires independent numerical tests.

\subsection{Perturbations of the derivative table}
Let \(\varepsilon_{\rm tab}>0\) bound the absolute change in each normalized numerator and denominator control. The Bernstein basis is nonnegative and sums to one. For a nonnegative trial margin and \(\|d\|_1\leq1\), replacing \(A_i(s)d\) by \(A_i(s)d-\varepsilon_{\rm tab}\) and \(b_i(s)\) by \(b_i(s)+\varepsilon_{\rm tab}\) gives a conservative lower-bound test. In the dual test we add \(\varepsilon_{\rm tab}\sum_l\lambda_l\) to the absolute numerator and subtract the same amount from the denominator, checking that it remains positive. Re-evaluating these inequalities proves that nine remains the smallest count for the 90\% target at \(\varepsilon_{\rm tab}=10^{-7}\). The identity of the best nine-term set persists at \(10^{-8}\).

An independent calculation of the tangent sensitivities checks all \(240\times 3\times17\) entries of the adjoint table. The largest absolute difference is below \(2.24\times10^{-9}\). This agreement is a numerical diagnostic. A rigorous forward-error bound for the discrete Jacobian solves would also have to account for errors common to the two implementations.

\FloatBarrier
\section{Continuous certificates and uniqueness}\label{sharp}
Fix a support \(J\) of size \(k\). For \(l=1,\ldots,k\), let \(i_l\) be a proposed active row and \(s_l\) its contact position, where the trial direction attains its lowest rate. For \(j\in J\), form the matrix \(B\) and vector \(g\) with entries \(B_{lj}=A_{i_l,j}(s_l)\) and \(g_l=b_{i_l}(s_l)\). Write \(d\) for the direction restricted to \(J\), \(\epsilon\) for its componentwise sign vector and \(\gamma\) for the candidate common rate. Primes denote derivatives in \(s\). The contact and normalization equations are

\begin{equation}\label{active}
Bd=\gamma g,\qquad \epsilon^{\mathsf T}d=1,\qquad A^\prime_{i_l,J}(s_l)d=\gamma b^\prime_{i_l}(s_l)\quad(0<s_l<1) .
\end{equation}
The interior positions are also unknowns. The contact equations \(Bd=\gamma g\) include both interior and endpoint contacts. To verify a candidate, enclose a root of this polynomial system and check the signs of \(d\). For a contact row let \(F_l(s)=A_{i_l,J}(s)d-\gamma b_{i_l}(s)\). An interior double contact requires a positive quadratic coefficient of \(F_l\). A left endpoint contact requires a positive initial derivative and a positive value at the other endpoint. The derivative sign is reversed for a right endpoint contact. For each row without a contact, impose the strict form of Eq. \eqref{cone}.

Assume \(B\) is invertible and the dual vector \(\mu\) solving \(B^{\mathsf T}\mu=\epsilon\) is strictly positive in every component. Then \(\gamma\mu^{\mathsf T}g=1\). A competing direction \(x\), restricted to \(J\) with \(\|x\|_1\leq1\) and a margin at least \(\gamma\), satisfies

\begin{equation}\label{sat}
1=\gamma\mu^{\mathsf T}g\leq\mu^{\mathsf T}Bx=\epsilon^{\mathsf T}x\leq\|x\|_1\leq1 .
\end{equation}
All inequalities are equalities. Strict positivity of every multiplier forces \(Bx=\gamma g\), whence \(x=d\). For budgets six through twelve, all other supports of the same size have separate upper bounds below the certified lower bound. At twelve terms the absolute dual coefficients on the five unused columns are below 0.500001. Any nonzero entry on one of these columns would make the norm inequality strict, proving global uniqueness even when all 17 columns are allowed.

To verify a numerical root, let \(\mathcal F\) denote the polynomial residual, \(z_0\) a rational center, \(R_0\) a rational approximate inverse Jacobian, and \(X\) the closed infinity-norm box centered at \(z_0\) with radius \(r_X>0\). Write \(I\) for the identity matrix and \(\mathcal F^\prime\) for the Jacobian. Let \(x\) range over \(X\). Denote the size of the correction at the center by \(a_X\) and an upper bound on the derivative norm of the fixed-point map by \(c_X\). With the induced infinity norm for matrices, exact rational interval evaluation~\cite{interval,rump} gives

\begin{equation}\label{contract}
a_X=\|R_0\mathcal F(z_0)\|_\infty,\quad c_X\geq\sup_{x\in X}\|I-R_0\mathcal F^\prime(x)\|_\infty,\quad a_X+c_Xr_X<r_X .
\end{equation}
The final inequality makes \(x\mapsto x-R_0\mathcal F(x)\) a contraction from the box to itself. At the center, \(\|I-R_0\mathcal F^\prime(z_0)\|_\infty\leq c_X<1\) implies that \(R_0\mathcal F^\prime(z_0)\) is invertible, hence so is \(R_0\). The fixed point is therefore a root. The seven primal systems in Eq. \eqref{active} use \(r_X=10^{-46}\), and their linear dual systems use \(r_X=10^{-30}\). These radii measure the arithmetic enclosures of the chosen rational model.

For a transition \(\rho_k\), replace the contact equations by \(A_{i_l,J}(s_l)d=0\), with moving right contacts \(s_l=\rho_k\). Interior contacts also satisfy \(A^\prime_{i_l,J}(s_l)d=0\). The contact multipliers \(\lambda_l\) satisfy \(\sum_l\lambda_l=1\) and \(\lambda_l>0\), and the weighted sum in each supported column is zero. Taking the inner product with \(d\) shows that one column equation with a nonzero direction coefficient is redundant. The same interval test uses \(r_X=10^{-42}\).

Let \(L<\rho_k\) be the lower bracket at which competing supports have been excluded, and let \(d_L\) be a direction giving strict descent on \([0,L]\) for the surviving support. For the limiting direction \(d_\star\), all zero contacts below \(\rho_k\) lie in \([0,L]\). Fix \(\sigma<\rho_k\). By continuity, the corresponding rows are positive along \(d_L\) in a relative neighborhood of the zero set. On the compact complement, their values along \(d_\star\) have a strictly positive minimum. For a sufficiently small positive scalar \(\delta_d\), normalizing \(d_\star+\delta_d d_L\) therefore gives a strictly feasible direction. At \(\rho_k\) the zero mixture precludes strict descent. This proves the endpoint convention in Table \ref{radius}.

\FloatBarrier
\section{Calibration and finite displacements}\label{training}
\subsection{A check on the differential prediction}
For each design row \(i\), we start from its own H or G weight. For the optimal nine-term direction \(d\) with \(\|d\|_1=1\), use the step \(\varepsilon=1/64\) and multiply each weight by \(\exp\{\varepsilon[y_f(d)-\min_{f^\prime}y_{f^\prime}(d)]\}\). The minimum spans all interior faces. This common shift of the log scores leaves the constrained minimizer unchanged. We recompute the reconstruction at prescribed means and the coupled steady solution. Let \(E_{i,\varepsilon}(t)\) be the wall error norm at the new weight and \(E_{i,0}(t)\) the norm at the starting weight for the same row. The maximum of \(E_{i,\varepsilon}(t)/E_{i,0}(t)\) over all rows and \(t\in[0,1]\) is 0.99987718. The later finite fit uses the smaller H or G error in Eq. \eqref{ratio}.

The ratio of the observed decrease in squared error to its first-order prediction, including every position on each path, lies between 0.96977 and 1.00734. This small displacement checks the sign and scale of the derivative. The finite coefficients in the article are refitted on the selected support and do not equal this test displacement.

\subsection{Selection of the finite coefficients}
The first-order calculation uses all 120 design flows. The finite fit uses a smaller working set to limit repeated steady solves. An initial endpoint fit used 30 flows. A separate pilot with a path penalty was used to select the working set. We evaluated this pilot on the 114 design flows with \(n\leq36\), retaining the six largest endpoint ratios, three largest full-path ratios, largest path ratio for each angle and largest endpoint ratio for each angle and flow direction. Their union contained 23 flows. Adding constraints within \(10^{-6}\) of a predicted linearized maximum brought in four more flows for the endpoint predictor and one further flow for a path predictor with screening factor 1.25. The resulting 28 flows were held fixed.

Let \(\chi\) be the energy-mixing exponent, so that the fully active base weight is \(H_f^\chi\widetilde G_f^{\,1-\chi}\). Starting from the 30-flow endpoint fit with \(\chi=0\), we refitted the endpoint objective on the 28 flows and used its best iterate as the initial point of the path fit. Each candidate came from a constrained linearization with an initial maximum-norm trust radius of 0.08 and was evaluated with new steady solutions. The full objective uses the maximum endpoint log ratio, a full-path penalty with shift \(\log c\) and \(c=1.5\), a mean endpoint log term of weight 0.05, and a squared coefficient norm of weight 0.006. The smallest objective among the initial point and twelve subsequent trials was 0.01823526. The coefficients are stored at binary64 precision.

The largest endpoint ratio in Eq. \eqref{ratio} was 1.01708 and the largest full-path ratio was 1.52558 on this working set. The path penalty shifts the log ratio by \(\log c\) and permits ratios \(R_b^{\max}>c\). The preceding small-step test measures agreement with the local derivative prediction. The finite fit chooses the coefficients used in the article.

\FloatBarrier
\section{Verification of the laminar wall stresses}\label{checks}
We selected the two illustrative flows after examining the numerical results. For the wedge we compared the lower-wall profiles, the largest segment error and the error over both walls. Figure 2 uses the finest grid of the sequence at \(\alpha=9^\circ\), \(Re=23\) and \(R=224\), where the local ordering is clear over a continuous part of the wall. The accompanying data include the other converging flows examined. The geometric coefficients were held fixed throughout. All four schemes use the same grid, boundary conditions and quadrature for a given case.

\begin{table}[!htbp]
\caption{Relative shear errors \(E_b(0)\) at prescribed means and \(E_b(1)\) at computed means, where \(b\) is the indicated scheme. The first two numerical columns cover the two wedge walls together or the inner annular wall. The last column covers the outer annular wall at computed means. Entries are multiplied by \(10^6\) for the wedge and \(10^2\) for the annulus.}\label{illustrated}
\centering\setlength{\tabcolsep}{4pt}
\footnotesize
\begin{tabular}{@{}lrrrr@{}}
\toprule
Flow & Scheme & Prescribed & Computed & Outer wall \\
\midrule
Wedge & HW+H & 13.2728 & 3.2407 & n/a \\
Wedge & PW+P & 6.2140 & 1.2138 & n/a \\
Wedge & OW+H & 4.0875 & 1.0108 & n/a \\
Wedge & OW+S & 2.9374 & 0.9339 & n/a \\
Annulus & HW+H & 0.6613 & 1.8155 & 8.1019 \\
Annulus & PW+P & 0.6683 & 3.1871 & 11.2856 \\
Annulus & OW+H & 0.2256 & 0.7860 & 4.9614 \\
Annulus & OW+S & 0.1599 & 0.5400 & 3.4967 \\
\bottomrule
\end{tabular}
\end{table}
We evaluate the reconstructed stresses again on the same faces. Increasing the number of Gauss points per face from four to sixteen gives maximum absolute changes of approximately \(7.055\times10^{-12}\) on the wedge and \(5.204\times10^{-7}\) on the annulus. These changes are small compared with the separation of OW+H and OW+S in Table \ref{illustrated}.

\subsection{Sensitivity to grid resolution}
In the converging wedge, we use \(n\) cells in each direction at half-angle \(9^\circ\) and Reynolds number 23. The ratio \(R\) of the first wall-edge length to the first normal spacing at the narrow end is 224. On the annulus, \(n\) counts angular cells and \(R=224\) denotes nominal stretch based on uniform angular spacing. Let \(\delta=0.70\) be the angular modulation amplitude. For uniform auxiliary angles \(s_j=2\pi j/n\), \(j=0,\ldots,n\), the physical angles are \(\vartheta_j=-(s_j+\delta\sin s_j)\). The grid and all geometric factors are recomputed at each resolution, with all fitted coefficients fixed.

Denote by \(E\) with a scheme subscript the relative shear error at computed means over both wedge walls or on the inner polygon. For consecutive wedge grids let \(n_1<n_2\) be their cell counts in each direction and let \(E_1,E_2\) be their respective OW+S errors.

\begin{table}[!htbp]
\caption{Relative shear error at the computed means. The last column is \(100(1-E_{\mathrm{OW+S}}/E_{\mathrm{OW+H}})\) in percent.}\label{levels}
\centering\setlength{\tabcolsep}{4pt}
\scriptsize
\begin{tabular}{@{}lrrrrrr@{}}
\toprule
Flow & Grid & HW+H & PW+P & OW+H & OW+S & Gain \\
\midrule
Wedge & \(18\times18\) & \(2.5244\times10^{-4}\) & \(1.8796\times10^{-4}\) & \(5.8430\times10^{-5}\) & \(3.6822\times10^{-5}\) & 36.98 \\
Wedge & \(22\times22\) & \(1.1644\times10^{-4}\) & \(6.7705\times10^{-5}\) & \(2.1295\times10^{-5}\) & \(1.3835\times10^{-5}\) & 35.03 \\
Wedge & \(26\times26\) & \(5.8660\times10^{-5}\) & \(2.7462\times10^{-5}\) & \(1.1081\times10^{-5}\) & \(8.1069\times10^{-6}\) & 26.84 \\
Wedge & \(30\times30\) & \(3.1376\times10^{-5}\) & \(1.2525\times10^{-5}\) & \(6.6233\times10^{-6}\) & \(5.2588\times10^{-6}\) & 20.60 \\
Wedge & \(34\times34\) & \(1.7762\times10^{-5}\) & \(6.4665\times10^{-6}\) & \(4.2200\times10^{-6}\) & \(3.5270\times10^{-6}\) & 16.42 \\
Wedge & \(38\times38\) & \(1.0657\times10^{-5}\) & \(3.7672\times10^{-6}\) & \(2.8093\times10^{-6}\) & \(2.4326\times10^{-6}\) & 13.41 \\
Wedge & \(42\times42\) & \(6.7822\times10^{-6}\) & \(2.4222\times10^{-6}\) & \(1.9389\times10^{-6}\) & \(1.7239\times10^{-6}\) & 11.09 \\
Wedge & \(50\times50\) & \(3.2407\times10^{-6}\) & \(1.2138\times10^{-6}\) & \(1.0108\times10^{-6}\) & \(9.3393\times10^{-7}\) & 7.60 \\
Annulus & \(40\times12\) & \(1.8155\times10^{-2}\) & \(3.1871\times10^{-2}\) & \(7.8601\times10^{-3}\) & \(5.3997\times10^{-3}\) & 31.30 \\
Annulus & \(56\times16\) & \(5.0424\times10^{-3}\) & \(4.9196\times10^{-3}\) & \(1.1983\times10^{-3}\) & \(7.5435\times10^{-4}\) & 37.05 \\
\bottomrule
\end{tabular}
\end{table}
OW+S gives the smallest two-wall error at every wedge resolution in Table \ref{levels}. Its relative advantage over OW+H decreases from 36.98\% to 7.60\% as the mesh is refined. The last three successive slopes \(\log(E_1/E_2)/\log(n_2/n_1)\) for OW+S, starting at \(n_1=34\), are 3.34, 3.44 and 3.52. The grading changes with \(n\), so these values characterize this grid sequence only. Refinement in the annulus also changes the polygon on which traction is measured.

We repeated the reconstruction with two sparse elimination orderings and iterative refinement. Over the grids in Table \ref{levels}, the maximum absolute change in the normalized error from the choice of ordering was below \(1.4\times10^{-13}\). The largest absolute discrepancy between a diagonal entry of the exchange experiment and the stored error was below \(2.6\times10^{-13}\).

\FloatBarrier
\section{Turbulent wall flows}\label{ransdetail}
\subsection{Transport, reconstruction and iteration on the plate}
The flat-plate solver advances the compressible Reynolds-averaged Navier–Stokes (RANS) equations and the Spalart–Allmaras (SA) transport equation~\cite{samodel,tmrsa}. Let \(\rho\) denote density, \(u,v\) the streamwise and wall-normal velocity components, and \(E_{\rm tot}\) the total energy per unit mass. The four conserved flow variables are \(\rho,\rho u,\rho v,\rho E_{\rm tot}\). Write \(\widetilde\nu\) for the SA working variable and \(q=\rho\widetilde\nu\) for the density-weighted quantity advanced by the solver.

The four interior weights are HW+H, PW+P, OW+H and OW+S. A Cartesian derivative of order \(k\in\{0,1,2,3\}\) has a squared-jump coefficient \(\beta_f W_k d_f^{2k}/S_f\) in the physical line integral. We match all 27,026 interior faces by adjacent cell indices and check the face lengths and centroid distances before assembly. The boundary terms are unchanged. Each local block with nine reconstruction coefficients is diagonally equilibrated before inversion by singular value decomposition.

The gas has a specific heat ratio of 1.4. The molecular and turbulent Prandtl numbers are 0.72 and 0.9. Sutherland viscosity uses a freestream temperature \(T_\infty=296.15\,\mathrm K\) and a constant of \(110.4\,\mathrm K\). Let \(\mu\) be the local molecular dynamic viscosity and \(\nu=\mu/\rho\) the molecular kinematic viscosity. With \(\infty\) indicating a freestream value, we prescribe \(\widetilde\nu_\infty=3\nu_\infty\).

Let \(d_w\) be the minimum distance from the cell centroid to the wall segments. We use it at all source quadrature points in that cell. Let \(x,y\) denote the streamwise and wall-normal coordinates. Write \(\Omega_v=|\partial_xv-\partial_yu|\) for the vorticity magnitude and \(\chi_{\mathrm{SA}}=\widetilde\nu/\nu\) for the viscosity ratio. The viscous damping functions \(f_{v1},f_{v2}\) and the correction factor \(f_{t2}\) in the production and destruction terms are~\cite{samodel,tmrsa}

\begin{equation}\label{saaux}
\begin{aligned} f_{v1}&=\frac{\chi_{\mathrm{SA}}^3}{\chi_{\mathrm{SA}}^3+7.1^3},\qquad f_{v2}=1-\frac{\chi_{\mathrm{SA}}}{1+\chi_{\mathrm{SA}}f_{v1}},\\ f_{t2}&=1.2\exp(-0.5\chi_{\mathrm{SA}}^2).\end{aligned}
\end{equation}
With the von Kármán constant \(\kappa=0.41\), we set the modified vorticity \(\widehat S\) and the ratio \(r\) entering wall destruction as follows in dimensional variables~\cite{tmrsa}.

\begin{equation}\label{salimits}
\begin{aligned} \widehat S&=\max\left\{\Omega_v+\frac{\widetilde\nu f_{v2}}{\kappa^2d_w^2},\,0.3\Omega_v\right\},\\ r&=\begin{cases}\min\left\{\dfrac{\widetilde\nu}{\widehat S\kappa^2d_w^2},10\right\},&\widehat S>0,\\10,&\widehat S=0.\end{cases}\end{aligned}
\end{equation}
The solver uses the Roe flux and lower–upper symmetric Gauss–Seidel iteration~\cite{roe,lusgs}. The local pseudo-time step corresponds to a Courant number of 50. One reconstruction sweep precedes each flow update. In cell \(K\), denote the cell mean by \(\bar q_K\) and the polynomial fluctuation with zero cell mean by \(q_K^\prime\). Their sum gives the reconstructed field \(q_K=\bar q_K+q_K^\prime\). Let \(i\) index the volume and nonwall face quadrature points \(x_i\). Set \(b_{q,K}=\max\{0,-\min_i q_K^\prime(x_i)\}\). The volume source and face flux use the same limited polynomial \(q_K^{\,p}\) with scale factor \(\lambda_K\),

\begin{equation}\label{sapositivity}
q_K^{\,p}=\bar q_K+\lambda_K q_K^\prime,\qquad \lambda_K=\begin{cases}\min\{1,(1-10^{-6})\bar q_K/b_{q,K}\},&b_{q,K}>0,\\1,&b_{q,K}=0.\end{cases}
\end{equation}
The rescaling preserves the cell mean and bounds each sampled value below by \(10^{-6}\bar q_K\) for a positive mean. At the wall we prescribe \(q=0\). For a tentative increment \(\delta q\) that would give a nonpositive mean, the solver instead multiplies \(\bar q_K\) by \(\exp[\max\{-32,\delta q/(\bar q_K+10^{-6})\}]\) and imposes a floor of \(10^{-16}\). Rounded zeros in the common restart use the same floor. The archive records the number of affected means and the number of cells rescaled at each diagnostic step.

\subsection{Reference data and iterative changes}
The reference data are the zero-pressure-gradient flat-plate solutions from the Computational Fluids Laboratory 3-Dimensional (CFL3D) and Fully Unstructured Navier–Stokes 3D (FUN3D) solvers~\cite{cflcode,funcode}. They come from the \(545\times385\) point grid published for turbulence-model verification by the Turbulence Modeling Resource~\cite{resref,tmrplate}. Multi-code grid-convergence studies provide context for comparisons to these discrete reference solutions~\cite{gridref}. Each reference supplies its own denominator in the friction discrepancy.

Let \(\rho_\infty\) and \(U_\infty\) be the freestream density and speed. Write \(n_w\) for the unit wall normal pointing into the fluid and \(\boldsymbol{t}\) for the downstream unit tangent. The traction exerted by the fluid on the body in the direction of \(\boldsymbol{t}\) is denoted by \(\tau_{w,t}\). We compare the skin-friction coefficient \(C_f\) with a reference \(C_{f,r}\). Let \(i\) index wall quadrature points, with weights \(w_i>0\) that include the length of the corresponding segment. The subscript \(i\) denotes evaluation at that point. On a comparison interval with a nonzero reference norm, the relative discrepancy is \(E_f\), defined along with \(C_f\) by

\begin{equation}\label{cfrans}
C_f=\frac{2\tau_{w,t}}{\rho_\infty U_\infty^2},\qquad E_f=\left[\frac{\sum_i w_i(C_{f,i}-C_{f,r,i})^2}{\sum_i w_i C_{f,r,i}^2}\right]^{1/2}.
\end{equation}
For panel-averaged friction on the airfoil, \(i\) instead indexes the panels and \(w_i\) is the length of each panel.

We interpolate each published friction curve linearly between adjacent stations. Four Gauss points per wall face supply the viscous traction. For a face cut by an endpoint of the comparison interval, we interpolate these four values by a cubic and apply the same four-point rule to the retained segment. The cubic also gives the point value at the reference station \(x_*=0.970084071\).

Let \(y_1\) denote the first cell centroid distance to the wall and let \(\rho_w,\mu_w\) be the wall density and molecular dynamic viscosity. With \(\tau_w=\tau_{w,t}\) the signed tangential traction on the plate, the first-cell wall coordinate is \(y^+=y_1\sqrt{\rho_w|\tau_w|}/\mu_w\) in dimensional variables.

\begin{table}[!htbp]
\caption{Flat plate. Point values at \(x_*\) and differences \(100E_f\) from CFL3D over the indicated intervals. The last column uses FUN3D over \([0.2,1.8]\).}\label{splate}
\centering\setlength{\tabcolsep}{4pt}
\footnotesize
\begin{tabular}{@{}lrrrrrr@{}}
\toprule
Scheme & \(10^3C_f\) & \(y^+\) & [0.1,1.9] & [0.2,1.8] & [0.4,1.6] & FUN3D \\
\midrule
HW+H & 2.72675 & 0.366 & 1.655 & 1.385 & 0.810 & 1.401 \\
PW+P & 2.63393 & 0.360 & 2.622 & 2.680 & 2.803 & 2.665 \\
OW+H & 2.73200 & 0.366 & 1.149 & 1.065 & 1.042 & 1.083 \\
OW+S & 2.73031 & 0.366 & 1.115 & 1.002 & 0.974 & 1.020 \\
\bottomrule
\end{tabular}
\end{table}
Table \ref{splate} compares the point value at \(x_*\) with the integrated discrepancies for three intervals. The reference values of \(10^3 C_f(x_*)\) are 2.70562 for CFL3D and 2.70540 for FUN3D. The smaller local deviation of HW+H near this station is consistent with the upstream values in Table \ref{ssegments}. Including the downstream part of the plate gives the smallest \(E_f\) for OW+S on both \([0.2,1.8]\) and \([0.1,1.9]\).

Table \ref{ssegments} resolves the comparison interval into equal upstream and downstream halves. We split the wall faces at \(x=1\) and at the tabulation points of both references. On each resulting segment, the squared difference of the cubic friction interpolant and a linear reference has degree at most six. The four-point Gauss rule is exact for polynomials of this degree. Pooling the two numerators and denominators separately changes the original full-interval \(E_f\) by less than \(7\times10^{-8}\) for every scheme and reference.

\begin{table}[!htbp]
\caption{Flat-plate skin friction. Each entry is \(100E_f\) normalized with the reference norm on the indicated half of the comparison interval.}\label{ssegments}
\centering\setlength{\tabcolsep}{4pt}
\footnotesize
\begin{tabular}{@{}lrrrrr@{}}
\toprule
Interval & Reference & HW+H & PW+P & OW+H & OW+S \\
\midrule
\([0.2,1]\) & CFL3D & 0.8397 & 2.8625 & 1.1620 & 1.0965 \\
\([0.2,1]\) & FUN3D & 0.8629 & 2.8412 & 1.1858 & 1.1203 \\
\([1,1.8]\) & CFL3D & 1.8742 & 2.4197 & 0.9237 & 0.8624 \\
\([1,1.8]\) & FUN3D & 1.8862 & 2.4146 & 0.9317 & 0.8707 \\
\bottomrule
\end{tabular}
\end{table}
\begin{table}[!htbp]
\caption{Volume-weighted mean absolute spatial residual at step 112000 divided by its value at the first evaluation. The columns correspond to continuity, both momentum equations, total energy and SA transport, before implicit preconditioning.}\label{sresid}
\centering\setlength{\tabcolsep}{4pt}
\scriptsize
\begin{tabular}{@{}lrrrrr@{}}
\toprule
Scheme & \(\rho\) & \(\rho u\) & \(\rho v\) & \(\rho E_{\rm tot}\) & \(q\) \\
\midrule
HW+H & \(4.82\times10^{-4}\) & \(6.48\times10^{-5}\) & \(1.86\times10^{-5}\) & \(1.34\times10^{-5}\) & \(1.61\times10^{-5}\) \\
PW+P & \(2.03\times10^{-4}\) & \(4.47\times10^{-5}\) & \(4.51\times10^{-4}\) & \(3.82\times10^{-5}\) & \(2.60\times10^{-5}\) \\
OW+H & \(4.65\times10^{-4}\) & \(7.09\times10^{-5}\) & \(2.38\times10^{-5}\) & \(1.43\times10^{-5}\) & \(7.51\times10^{-5}\) \\
OW+S & \(4.98\times10^{-4}\) & \(5.87\times10^{-5}\) & \(7.27\times10^{-5}\) & \(2.03\times10^{-5}\) & \(2.06\times10^{-5}\) \\
\bottomrule
\end{tabular}
\end{table}
For a common terminal step \(N\), we compare the sampled \(C_f\) fields with \(C_f^{(N)}\) in the same length-weighted norm over \([0.2,1.8]\). Every 250th step in \([N-2000,N]\) enters the maximum. This quantity measures the remaining change in the observable. Table \ref{sresid} separately reports the equation residuals. All four methods use the same executable within each stage. We restart each run from its own five cell means after 7000 and 40,000 updates. At the latter restart, we perform 200 additional reconstruction sweeps with the means held fixed. All convergence checks use the last stage.

For the last stage we use selective frequency damping in pseudo time~\cite{sfd}. Let \(Q\) collect the five current cell means and \(Z\) the corresponding filtered state, initially \(Z=Q\). Given the current reconstruction, \(F(Q)\) is the provisional undamped update. Write \(D_Z\) for the difference between that update and \(Z\), and \(a_Z\) for the fraction exchanged by exact integration over one iteration with rate 0.01 in each direction. The superscript \(+\) denotes the states after exchange,

\begin{equation}\label{filtermix}
D_Z=F(Q)-Z,\quad a_Z=\tfrac12(1-e^{-0.02}),\quad Q^+=F(Q)-a_ZD_Z,\quad Z^+=Z+a_ZD_Z.
\end{equation}
At a fixed point \(Z^+=Z\) implies \(D_Z=0\), and hence \(Q=F(Q)=Z\). Conversely, any fixed point of the original iteration is preserved by taking \(Z=Q\). The residuals in Table \ref{sresid} are evaluated before the implicit solve and the exchange. The reported friction comes from the wall flux at the current state.

We require two consecutive checks 1000 iterations apart. In each 2000-step window the relative drift must be below \(5\times10^{-5}\) for wall friction, \(10^{-5}\) for density, momentum and energy, and \(5\times10^{-4}\) for the transported SA variable. We use volume-weighted norms for the cell means at 1000-step intervals, combining both momentum components. Each residual ratio must be below \(10^{-3}\). For each reference and each comparison of OW+S with HW+H or OW+H, the sum of the largest absolute changes in the two values of \(E_f\) must be less than one tenth of the final gap.

\begin{table}[!htbp]
\caption{Final iteration checks. Columns 2 to 4 give the maximum relative drifts in friction, the mean-flow variables and the SA variable over the last 2000 iterations. Column 5 is the largest terminal residual ratio. Column 6 gives the largest sampled local ratio of the provisional difference in Eq. \eqref{filtermix} to one plus the absolute provisional value, taken over every component and cell. This last diagnostic is distinct from the volume norms and need not be small at every point.}\label{stabledrift}
\centering\setlength{\tabcolsep}{4pt}
\scriptsize
\begin{tabular}{@{}lrrrrr@{}}
\toprule
Scheme & Friction & Flow & SA & Residual & Local \\
\midrule
HW+H & \(2.67\times10^{-5}\) & \(3.55\times10^{-6}\) & \(7.92\times10^{-5}\) & \(4.82\times10^{-4}\) & \(1.23\times10^{-4}\) \\
PW+P & \(4.72\times10^{-5}\) & \(2.71\times10^{-6}\) & \(2.04\times10^{-4}\) & \(4.51\times10^{-4}\) & \(6.94\times10^{-4}\) \\
OW+H & \(1.71\times10^{-5}\) & \(4.31\times10^{-6}\) & \(1.01\times10^{-4}\) & \(4.65\times10^{-4}\) & \(1.34\times10^{-2}\) \\
OW+S & \(1.67\times10^{-5}\) & \(3.56\times10^{-6}\) & \(8.76\times10^{-5}\) & \(4.98\times10^{-4}\) & \(2.51\times10^{-4}\) \\
\bottomrule
\end{tabular}
\end{table}
\begin{figure}[!htbp]
\centering
\includegraphics[width=1.0\linewidth]{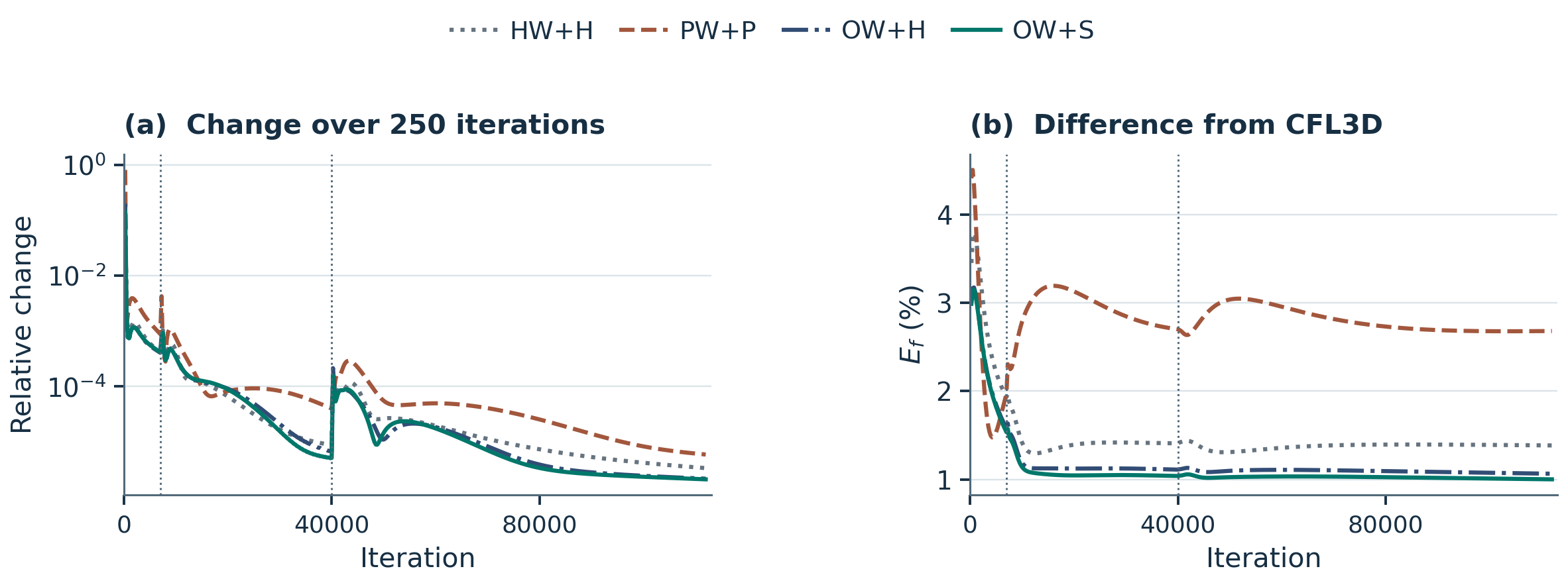}
\caption{Flat-plate iteration history. (a) Relative changes over successive 250-step intervals. The dotted vertical lines indicate the restarts. (b) Friction discrepancy from CFL3D, in percent, over \([0.2,1.8]\).}\label{ranshistory}
\end{figure}
\subsection{Velocity transfer and wall traction on the airfoil}
For the National Advisory Committee for Aeronautics (NACA) 0012 airfoil at \(15^\circ\) incidence, the velocity field and wall traction come from the same Spalart–Allmaras solution at iteration 50,000~\cite{thesis,stretch}. Integrating the pressure and signed shear with the original unit-length normalization gives lift and drag coefficients of 1.50728 and 0.02885. These values agree with the force history and with the HW results for grid 3 in Table 4.2 of Zhou~\cite{thesis} to the reported precision.

This agreement identifies the archived field and checks the force integration. The traction and velocity data come from a single numerical solution. No new aerodynamic loads are inferred from the reconstructed velocities. We selected the grid in Table \ref{sair} after comparing the wall-normal coarsenings at fixed panel locations. The surface and full-airfoil discrepancies for each coarsening are supplied with the numerical tables.

To assess the effect of the outer extent of the strip, we keep the first two layers intact and apply the same pairing to the remaining layers. For depths of 22, 24 and 26 original layers, the reductions from OW+H to OW+S in full-airfoil \(E_f\) are 1.79\%, 1.45\% and 0.90\%, respectively. The ranking depends on the grouping of the innermost layers. These comparisons concern reconstruction on a common archived field.

For each quadrilateral \(K\) of the coarser strip, intersect \(K\) with the cells \(J\) of the original mixed grid. Let \(u_J\) be the velocity vector stored for cell \(J\), \(\bar u_K\) the transferred mean velocity in cell \(K\), and \(|K|\) and \(|K\cap J|\) the areas of the target cell and the intersection. The piecewise constant form of conservative projection~\cite{remap} gives

\begin{equation}\label{airprojection}
\bar u_K=\frac{1}{|K|}\sum_J |K\cap J|\,u_J .
\end{equation}
This operation preserves the integral of the piecewise constant velocity over the covered region. The maximum relative uncovered or excess area of any target cell is below \(3\times10^{-14}\). We use three-point integration of the original wall data and four-point integration of the reconstructed derivative on each retained panel. With a second sparse ordering the change in reconstructed friction, normalized by the reference norm, stays below \(8\times10^{-14}\).

For the airfoil, let \(\overline C_{f,i}\) and \(\overline C_{f,r,i}\) be the reconstructed and archived friction coefficients averaged over panel \(i\), with \(w_i\) its length. We denote the length-weighted relative \(L^1\) and \(L^2\) discrepancies by \(E_{f,1}\) and \(E_{f,2}\), respectively. We sum over the selected surface or both surfaces together before normalization.

\begin{equation}\label{airerrors}
\begin{aligned} E_{f,1}&=\frac{\sum_i w_i|\overline C_{f,i}-\overline C_{f,r,i}|}{\sum_i w_i|\overline C_{f,r,i}|},\\ E_{f,2}&=\left[\frac{\sum_i w_i(\overline C_{f,i}-\overline C_{f,r,i})^2}{\sum_i w_i\overline C_{f,r,i}^{\,2}}\right]^{1/2}.\end{aligned}
\end{equation}
\begin{table}[!htbp]
\caption{NACA 0012 at \(15^\circ\). The first two layers are retained and layers 3 through 24 are paired. Columns 2 and 3 show the relative \(L^2\) discrepancy on each surface in percent. The last two columns pool both surfaces before normalization.}\label{sair}
\centering\setlength{\tabcolsep}{4pt}
\footnotesize
\begin{tabular}{@{}lrrrr@{}}
\toprule
Scheme & Upper & Lower & Both, \(L^2\) & Both, \(L^1\) \\
\midrule
HW+H & 1.9524 & 3.1489 & 2.4264 & 1.7007 \\
PW+P & 2.6124 & 3.8525 & 3.0904 & 2.0990 \\
OW+H & 1.7181 & 3.0886 & 2.2785 & 1.6896 \\
OW+S & 1.7001 & 3.0363 & 2.2455 & 1.6883 \\
\bottomrule
\end{tabular}
\end{table}

\FloatBarrier
\section{Reproduction and scope of the certificates}\label{verification}
The independent implementation computes the face multipliers from vertices and cell connectivity. The verification package includes the coefficients at full precision, numerical tables, wall-friction samples and scripts for comparing the reported functionals with the tabulated data.

The certificate directory provides the integer data, a rational verifier and the Lean 4 sources for the 90\% threshold~\cite{lean}. The lower bound at nine terms and the upper bounds at eight and seventeen were replayed with Lean 4.24.0. The verifier also compares the embedded integer table and the nine-term witness with the exported data. The same bounds imply the minimum of nine terms throughout the target interval from 88\% to 92\%. The accompanying Lean source applies this implication to the archived table. A separate Lean file verifies the scalar inequalities yielding the factor \(25/16\) in the reconstruction energy bound after the Cauchy–Schwarz step. The accompanying file RectangleLimit.lean checks the algebra of the uniform rectangular reduction from its two score values, the resulting exponential factors and the small-step range condition. CandidateGeometry.lean verifies the scale and exchange identities of the length and area contrasts and the boundary relations before and after normalization. Additional sources in the full archive cover the affine identity, the quadratic comparison, the six-term threshold and necessary-column implications.

The exhaustive classification of allowed sets, sharp support optima, positive-mixture envelopes and perturbation tests use separate rational arithmetic checkers. The root enclosures concern the polynomial systems formed from the recorded sensitivities. Neither a Lean proof nor an interval calculation for a stored table establishes a bound on the difference between a computed flow and a solution of the continuum equations.

\FloatBarrier